\documentclass[12pt]{article}
\usepackage[fontsize=12pt]{fontsize}
\usepackage[margin=1in]{geometry}

\usepackage{setspace}
\usepackage{cancel}

\usepackage{mathptmx}

\usepackage[greek,english]{babel}
\usepackage[T1]{fontenc}
\usepackage{braket}
\usepackage{cancel}
\usepackage[utf8]{inputenc}
\usepackage[hidelinks]{hyperref}
\usepackage[round]{natbib}
\usepackage{url}
\usepackage{mathrsfs}
\usepackage{authblk}
\usepackage{lipsum}
\usepackage{braket}
\usepackage{graphicx}
\usepackage{subcaption}

\usepackage{babel}
\usepackage{amssymb}
\usepackage{amsfonts}
\usepackage{amsmath}
\usepackage{amsthm}
\usepackage{xcolor}

\makeatletter
\AtBeginDocument{%
  \begingroup
  \normalsize
  \let\tmp@n@s\f@size
  \let\tmp@n@b\f@baselineskip
  \small
  \let\tmp@s@s\f@size
  \let\tmp@s@b\f@baselineskip
  \xdef\semismall@size{\fpeval{(\tmp@n@s+\tmp@s@s)/2}}%
  \xdef\semismall@baselineskip{\fpeval{(\tmp@n@b+\tmp@s@b)/2}}%
  \endgroup
}
\newcommand{\semismall}{\fontsize{\semismall@size}{\semismall@baselineskip}\selectfont}

\usepackage[]{footmisc}

\renewcommand\paragraph{\@startsection{paragraph}{4}{\z@}%
            {-2.5ex\@plus -1ex \@minus -.25ex}%
            {1.25ex \@plus .25ex}%
            {\normalfont\normalsize\bfseries}}
\makeatother
\usepackage[font=normalsize,font=onehalfspacing,labelfont=bf,justification=raggedright]{caption}
\usepackage{ragged2e}
\justifying

\usepackage{sectsty}

\sectionfont{\normalsize}
\subsectionfont{\normalsize}
\subsubsectionfont{\normalsize}
\paragraphfont{\normalsize}

\usepackage{microtype}

\DeclareMathOperator{\Tr}{Tr}

\AtBeginDocument{%
  \addtolength\abovedisplayskip{-0.25\baselineskip}%
  \addtolength\belowdisplayskip{-0.25\baselineskip}%
}

\title{\Large \vspace{-1em} Foundations of Quantum Statistical Mechanics\thanks{EYSC and YL co-led the writing of \S2. BG led the writing of \S3, and EYSC led the writing of \S4-5. We thank Kabir S. Bakshi, Niccolò Covoni, Aditya Jha, Luca Molinari, Brett Park, and Al Wilson for their helpful comments and suggestions, and especially Siddharth Muthukrishnan and David Wallace for their comments on \S3.}}
\author{\normalsize Eugene Y. S. Chua,\thanks{School of Humanities, Nanyang Technological University, email: eugene.chuays@ntu.edu.sg} \, Bixin Guo,\thanks{Department of Philosophy, Macalester College, email: bguo@macalester.edu} \, and Yichen Luo\thanks{School of Humanities, Nanyang Technological University, email: yichenluo.lyc@gmail.com}}
\date{\vspace{-1em} \small Preprint of 30 November 2026. \\ Forthcoming in the Philosophy of Physics section (ed. Alastair Wilson) of \\ \vspace{-0.25em} \textit{Comprehensive Philosophy of Science}, Elsevier.}

\begin{document}
\maketitle
\vspace{-2em}
\begin{abstract}
    \noindent We review the foundations of quantum statistical mechanics, with an eye on introducing philosophers of physics to its varied formalism and foundational results, and the new questions that arise for pre-existing philosophical ideas born out of classical statistical mechanics. New accounts of the approach to equilibrium emerge, including one driven by entanglement, while the classical Gibbsian-vs-Boltzmannian debate survives with blurrier boundaries. The problem of time's arrow finds some new proposed solutions, including new reasons for believing in a plurality of arrows, and new questions arise surrounding the limits of applicability of classical thermodynamics.\\

\end{abstract}
\vspace{-1.5em}


\begingroup
    \tableofcontents
\endgroup
\onehalfspacing

\section{Introduction} 

Much contemporary discussion in the philosophy of statistical mechanics takes the underlying dynamics of the world to be classical, despite classical mechanics being an approximation to the more fundamental quantum dynamics. One reason for doing so might be a matter of idealization: perhaps it is thought the conceptual issues and lessons highlighted by classical statistical mechanics (CSM) -- and, famously, its relationship to classical thermodynamics -- would remain untouched even if we moved into the quantum domain. That is, on this view, under `de-idealization' \citep{LuoForthcoming-LUODDB}, no new philosophical complications emerge.

As with many de-idealizations, some things do stay unchanged. For example, big conceptual questions about the (in-)compatibility of fundamental time-reversal symmetry and the direction of time largely do not seem to depend on quantum details too much.\footnote{But even this is not strictly true. What counts as time-reversal symmetry in quantum mechanics is not uncontroversial either -- see \citet{Albert2000, Earman2002TimeReversal, Roberts2017ThreeMyths, Callender2023KeepingItReal}.} And if we want to study how ideal gases might emerge from classical billiard ball models, there is no need to introduce quantum complications like the measurement problem.



Nonetheless, not all is quiet on the quantum front. The goal of this chapter is to highlight some ways that the generalization of CSM to the quantum domain, quantum statistical mechanics (QSM), can raise new questions -- and directions for research -- for philosophers of physics. Here, we aim to show that moving to QSM can lead to new questions about some well-entrenched philosophical topics such as 
\begin{itemize}
    \item \textbf{Equilibration}: How does QSM extend the classical story for the approach to equilibrium? 
    \item \textbf{The Gibbsian-vs.-Boltzmannian} Debate: How does QSM reshape the classical Gibbsian-vs.-Boltzmannian debate?
    \item \textbf{Time's Arrow}: How does QSM provide new temporal asymmetries over and above the classical thermodynamic arrow?
    \item \textbf{The Limits of Thermodynamics}: To what extent can we recover thermodynamic concepts such as work and temperature in QSM, and what does this teach us about the applicability of thermodynamics beyond classical domains?
\end{itemize}
To get to these questions, we will begin by introducing the foundations of QSM, starting from a quick introduction to the quantum mechanical formalism (setting aside, for now, the measurement problem), before building up towards some important results of QSM via what we call the total-system and sub-system approaches. In what follows, we assume basic familiarity with the contours of quantum mechanics, classical thermodynamics, and CSM. Furthermore, QSM is a large field in physics. To keep the scope manageable, we especially focus on results concerning the approach to equilibrium -- and the recovery of quantum thermodynamics.

\section{From quantum statistical mechanics to quantum thermodynamics: formalism and fundamental results} \label{QSMformalism}

\subsection{Quantum statistical mechanics}\label{subsec:QSM}

Quantum mechanics describes physical systems in terms of states in a complex Hilbert space $\mathcal H$ -- the quantum analogue of classical phase space (with crucial disanalogies).\footnote{Unlike a classical phase point in phase space, a pure quantum state in $\mathcal H$ does not assign simultaneously definite values to positions and momenta. Nevertheless, a density operator can be represented exactly by a so-called `Wigner function' $\mathcal{W}$ on phase space, a quasi-probability distribution which can take negative values. However, as \citet[\S9]{Wallace2021probabilityirreversibilitymodernstatistical} explains, sufficiently coarse phase-space cells can be represented by approximately commuting operators. Integrating $\mathcal{W}$ over such cells approximately reproduces the probabilities of coarse position-and-momentum measurements -- approximately playing the role of phase points. When quantum corrections to $\mathcal{W}$'s evolution are negligible, $\mathcal{W}$ also approximately obeys the classical Liouville equation. See also \citet{Thébault_2026}.} What one classically called a `microstate' is instead taken to be a pure state represented by a normalized vector $|\psi\rangle \in \mathcal H$, and observables are represented by self-adjoint operators rather than real-valued functions. 

The Hamiltonian operator $\hat H$ generates unitary time evolution in closed systems, and usually represents the energy in the context of QSM. A simple example: consider a finite-dimensional system with a time-independent Hamiltonian with normalized, mutually orthogonal energy eigenstates $\ket{E_n}$ and non-degenerate energy values $e_n$.\footnote{Each energy eigenvalue is distinct from the others.} Then
\begin{equation}
    \hat H|E_n\rangle= e_n\ket{E_n},\qquad
|\psi(t)\rangle=\sum_n c_n e^{-ie_nt/\hslash}\ket{E_n},
\qquad \sum_n|c_n|^2=1.
\end{equation}
The eigenvalues $e_n$ are possible energy measurement outcomes associated with the system being in energy eigenstates $\ket{E_n}$, and $c_n$ are complex coefficients of the initial state $\ket{\psi(0)}$ with associated Born probabilities $|c_n|^2$. 

From eigenstates it is a short step to the fundamental object of quantum statistical mechanics, the \textit{density matrix},\footnote{Local observable algebras in continuum relativistic quantum
field theory are typically of type~III and do not admit the usual trace operation. It would be interesting to consider how results developed here extend there.} a positive operator with unit trace:
\begin{equation}
\hat\rho=\sum_j p_j|\psi_j\rangle\langle\psi_j|,
\qquad p_j\geq0,\quad\sum_jp_j=1.
\end{equation}
$\ket{\psi_j}$ are normalized pure states and $p_j$ are their weights in this decomposition. The density matrix determines the probability distribution associated with any observable $\hat A$. In particular, its expectation value is 
\begin{equation}\label{tracerule}
    \langle\hat A\rangle_{\hat\rho}=\operatorname{Tr}(\hat\rho\hat A).
\end{equation} 
For closed or isolated systems with a time-independent Hamiltonian, $\hat \rho$ evolves unitarily under the von Neumann equation:
\begin{equation}
    i\hslash\frac{d\hat{\rho}}{dt}
    =
    [\hat H,\hat\rho],
\label{vonNeumanneq}
\end{equation}
or equivalently,
\begin{equation}
  \hat\rho(t)
    =
    e^{-i\hat Ht/\hslash}\hat\rho(0)e^{i\hat Ht/\hslash}.
\end{equation}
Thus, unitary evolution preserves the eigenvalues of $\hat\rho$, and hence a pure state stays pure.

A pure state can always be represented as a density matrix $\hat \rho=\ket{\psi}\bra{\psi}$. But density matrices can also represent \textit{mixed states}: a mixed density matrix cannot be represented by a single pure state in $\mathcal H$, and generally admits different decompositions into pure states. 

Why use density matrices? They conceptually play two roles: in a chosen orthonormal basis, their \textit{diagonal} values give the Born
probabilities for corresponding basis outcomes, while their \textit{off-diagonal} values determine quantum coherence between those basis states. A simple 2-dimensional visualization:
\begin{equation}
\hat\rho
=
\underbrace{
\begin{pmatrix}
a & 0\\
0 & 1-a
\end{pmatrix}
}_{\text{probabilities}}
+
\underbrace{
\begin{pmatrix}
0 & c\\
c^* & 0
\end{pmatrix}
}_{\text{quantum coherence}}.
\end{equation}
But we have to be careful in interpreting density matrices as statistical states in exactly the same way as CSM. In CSM, the statistical state is often used to represent epistemic ignorance about the actual and fundamental microstate of the system.\footnote{One can also interpret the statistical state \textit{objectively} in different ways. \citet{McCoy2020AlternativeInterpretation}'s approach treats statistical states as complete states in CSM which directly assign probabilities to observable outcomes without assuming the existence of precise microstates, while \citet{Wallace2025BareProbabilism}'s approach retains the idea that the statistical state in CSM is an objective probability distribution over such microstates. See \citet{Frigg2021-FRICSP-3} for criticisms, e.g. that McCoy's approach leaves the connection between statistical and thermodynamic equilibrium unexplained.} However, this particular `ignorance interpretation' is problematic for various reasons when applied to QSM, as discussed in \citet[\S5.4, \S5.8]{Hughes1989-HUGTSA-2}.\footnote{See also \citet[160-162]{Chua2021Entropy}.} The fact that any mixed $\hat \rho$ cannot be uniquely decomposed into a set of possible pure states means that a single $\hat \rho$ can represent a probability distribution over, say, $\{\ket{\uparrow_x}, \ket{\downarrow_x}\}$ or $\{\ket{\uparrow_z}, \ket{\downarrow_z}\}$. But \textit{if} $\hat \rho$ merely represents our ignorance about an assumed actual pure state of the system, and it represents this ignorance for \textit{different} sets of pure states at once, then this requires that the system is really \textit{both} in one of $\{\ket{\uparrow_x}, \ket{\downarrow_x}\}$ \textit{and} one of $\{\ket{\uparrow_z}, \ket{\downarrow_z}\}$ \textit{at the same time}. This is inconsistent since each eigenstate of x-spin is a superposition of z-spin eigenstates and vice-versa. 

To complicate matters concerning ignorance, even if we focus on a single basis (e.g., x-spin), the same formal $\hat \rho$ also admits two further interpretations qua mixed state: proper and improper mixtures, a distinction due to \citet{dEspagnat1976ConceptualFoundations}.\footnote{See also \citet{doi:10.1142/S0219749905001493}.} One common way to interpret proper mixtures is in terms of ignorance over possible pure states, so that systems are \textit{really} in one of many pure states and we know not which. Improper mixtures, however, are obtained when we trace out some degrees of freedom from a larger system to focus on a smaller sub-system. For a composite system comprising a system of interest $S$ and its complement (usually the environment) $B$, $\mathcal H=\mathcal H^S\otimes\mathcal H_{B}$, the sub-system has reduced density matrix $\hat \rho^S=\operatorname{Tr}_{B}\hat \rho$ given by:\footnote{See \citet[76]{NielsenChuang2010QuantumComputation}.}
\begin{equation}
    \hat\rho^S
    =
    \operatorname{Tr}_{B} \hat\rho
    =
    \sum_{i=1}^{n}
    \langle e_i|\hat\rho|e_i\rangle,
\end{equation}
where $\{\ket{e_i}\}_{i=1}^{n}$ is some orthonormal basis of the environment Hilbert space $\mathcal H_{B}$. All that's to say: the partial trace sums over the environment degrees of freedom of some larger possibly pure state, leaving a density matrix encoding a probability distribution over possible states of $S$. However, crucially, there can be such a non-trivial probability distribution \textit{even when the total state is pure} (and even if we are not ignorant of the pure state!) \citep[\S3.4]{Mori_2018}. The problem, of course, is that both proper and improper mixtures are represented by one and the same formal object. And there is reason to think that we are only ever dealing with improper mixtures:\footnote{See \citet{doi:10.1142/S0219749923500193} and references therein for some recent discussion about this distinction.} all of us and everything around us are certainly sub-systems of an extremely large system -- the universe -- and entangled in various ways with our environment. Because the effects of entanglement might be minuscule for small sub-systems in the lab, we can approximate their states as pure while regarding their exact reduced states as improper mixtures -- but we should think of the $\hat \rho$ we assign to them as improper. On such a view, we might think that proper mixtures are also \textit{idealizations}.

So far we have focused on states and dynamics in quantum mechanics, and how statistical considerations enter the picture via $\hat \rho$. But, of course, one of CSM's major roles was to connect fundamental dynamics to \textit{thermodynamics}. How does that connection play out in QSM? Here we'll largely follow \citet{Mori_2018}, but see also \citet{GogolinEisert2016,DAlessioEtAl2016} for alternative surveys.

\citet{vonNeumann1932} introduced an entropy formally analogous to the classical Gibbs entropy $S_G = -k_B \int \rho \ln \rho$ (with $k_B$ the Boltzmann constant and $\rho$ the classical statistical state), in terms of the density matrix $\hat \rho$:
\begin{equation}\label{SvonNeumann}
S_{\mathrm{vN}}(\hat \rho)
=-k_B\operatorname{Tr}(\hat \rho\ln \hat \rho)
=-k_B\sum_j r_j\ln r_j,
\end{equation}
where $r_j$ are the eigenvalues of $\hat \rho$, with $0\ln0 \overset{\text{def}}{=} 0$. $S_{\mathrm{vN}}$ vanishes for pure states and is positive for mixed states. 

Note that if $\hat \rho$ were a particularly special state, i.e., the \textit{maximally mixed state} over a particular Hilbert (sub-)space $\mathcal H$ with finite dimension $d = \mathrm{dim} \; \mathcal{H}$, then
\begin{equation}\label{notboltzmann}
    \hat \rho = \frac{\hat I}{d}
\end{equation}
with $\hat I$ the identity on $\mathcal{H}$. If the chosen subspace is an energy shell of dimension $d$, $\hat\rho$ assigns equal ‘microcanonical’ probabilities to its $d$ energy eigenstates. This special case of the von Neumann entropy is then:\footnote{See also \citet[15]{PelitiPigolotti2021StochasticThermodynamics} for how this assignment of microcanonical probabilities over energies is a `fundamental postulate' for statistical mechanics \textit{for isolated systems in thermal equilibrium}.}
\begin{equation}
S_{\mathrm{vN}}(\hat \rho)
=-k_B\operatorname{Tr}(\hat \rho\ln \hat \rho)
=-k_B\sum_j^d \frac{1}{d} \ln \frac{1}{d} = k_B \ln d
\end{equation}
The von Neumann entropy associated with a maximally mixed state, given some energy constraint, over a Hilbert space with dimension $d$ takes a `Boltzmann' form $k_B\ln d$ -- subtleties abound, as we'll see later. 

But note one immediate worry for using $S_{\mathrm{vN}}$ as the thermodynamic entropy of a closed system -- despite the nomenclature. In CSM, Liouville dynamics for isolated systems (which is the classical version of the von Neumann equation),
\begin{equation}\label{liouville}
    \frac{\partial \rho}{\partial t}+\{\rho,H\}=0,
\end{equation}
also preserves phase space volume over time: the Gibbs entropy $S_G$ does not change. Similarly, as mentioned earlier, unitary evolution preserves the eigenvalues of $\hat \rho$, and the total $S_{\mathrm{vN}}$ likewise remains constant for closed systems. On the face of it, $S_{\mathrm{vN}}$ fails to recover a crucial feature of the classical thermodynamic entropy: the entropy of an isolated system is supposed to increase over time, approaching a maximum only in thermal equilibrium \citep[\S\S3.1, 9.3]{GoldsteinEtAl2020Entropy}. 

What then needs to be done to recover the approach to equilibrium, i.e. equilibration? To get a better understanding of this, we should clarify what desideratum is at stake: what it means to recover equilibrium and equilibration. 

\subsection{Equilibrium: equilibration and thermalization}\label{subsec:equilibrium}

Equilibrium lies at the heart of phenomenological thermodynamics;\footnote{It is also sometimes known as `classical thermodynamics' \citep{Chua2023TFallsApart}, or `equilibrium thermodynamics' \citep{Wallace2025RelativisticThermodynamics}.} classical thermodynamic quantities (like temperature and thermodynamic entropy) are only well-defined on the space of equilibrium states. On the one hand, thermodynamic processes, governed by the Second Law of thermodynamics, presuppose a tendency of systems to approach equilibrium -- to equilibrate. One prominent characterization of equilibrium comes from \citet{BrownUffink2001MinusFirstLaw} via their `Minus-First Law':
\begin{quote}
\textit{An isolated system in an arbitrary initial state within a finite fixed volume will spontaneously attain a unique state of equilibrium.} \citep[528]{BrownUffink2001MinusFirstLaw} 
\end{quote}
An equilibrium state, thus defined, has the following properties given fixed external constraints and conserved quantities. First, once a system arrives in such a state, it remains in the same state in time thereafter; this equilibrium state is \textit{stationary}. Second, the equilibrium state is a \textit{stable attractor}: given any arbitrary initial state, a system will end up in equilibrium; furthermore, if the system is perturbed from equilibrium, it will spontaneously return to the original state of equilibrium. Third, the principle also requires that the equilibrium state is \textit{unique}. 

On the other hand, the Minus-First Law only identifies a rather generic class of \textit{equilibrium} states, towards which systems \textit{equilibrate}. But we must emphasize that equilibration does not entail \textit{thermalization}, the approach to thermal equilibrium, because this generic class of equilibria need not be \textit{thermal equilibria}. On top of the generic features above -- stability, attraction, stationarity, and uniqueness -- equilibria are thermal only when they additionally satisfy the various relations described by the Zeroth, First, and Second Laws of Thermodynamics, fixing how thermal equilibrium relates to heat flow, temperature, the heat / work distinction, energy, and entropy. Together, these characterize what it means for a system to be in thermal equilibrium in the classical equilibrium domain. Finally, if a system is in equilibrium with a heat bath at temperature $T$, among other things, classical statistical refinements to classical thermodynamics, following \citet{Gibbs1902}, also teach us that the statistical state of the system will be a Gibbs state at fixed $T$.\footnote{Gibbs called it the `canonical ensemble'.}

It should also be emphasized that the above features of equilibrium and thermality must become \textit{scale-relative} once we extend thermodynamics to CSM. Because of statistical fluctuations and recurrence theorems in CSM, ``[t]he equilibrium state cannot, in general, be permanent'' \citep[530]{BrownUffink2001MinusFirstLaw}. Rather, permanent thermal equilibrium should be understood as an \textit{idealization} relative to coarse-grained macroscopic timescales and variables. In turn, CSM -- and also QSM -- can be seen as a de-idealization which refines the equilibrium description by incorporating fluctuations and recurrences into it. 

Given this scale-relative characterization of equilibrium, whatever approach we adopt in QSM must achieve two explanatory tasks. First, for specified observables, we must explain why the relevant macroscopic values (or, in CSM and QSM, expectation values) approach approximately stable values and thereafter remain close to them for most times on the relevant timescales. We call this approach to approximately stationary values \textit{equilibration}. Second, we must also explain why those stationary values \textit{agree enough} with thermal behavior under appropriate constraints -- what we can call \textit{thermalization}. Both are, of course, relative to the observables and timescales at issue.

As we'll see below, QSM allows us to take scale-relativity seriously for \textit{observables} as well. We discuss two approaches to understanding equilibrium and equilibration. First, we consider how we might recover, from QSM, equilibrium and equilibration of large, isolated or closed, quantum systems and their familiar macroscopic observables -- the kind of quantities familiar from classical thermodynamics. Second, we discuss a novel feature of QSM: small sub-systems can also become `thermal' because of entanglement. In particular, while their local observables -- observables acting only on small numbers of degrees of freedom -- need not have the full physical meaning of familiar macroscopic thermodynamic variables, their expectation values can nonetheless be `thermal' in important ways.

\subsection{QSM: the total-system approach}\label{totalsystemapproach}

\subsubsection{Thermodynamic typicality and MATE}

The first approach is what we might call a `total-system' approach to QSM, because it works best for studying the usual macroscopic thermodynamic variables of large, approximately isolated or closed systems evolving unitarily.  

The central tool of this approach is the \textit{quantum Boltzmann entropy} $S_{\mathrm{qB}}$, rather than $S_{\mathrm{vN}}$ (which is stationary under unitary evolution). Like the classical Boltzmann entropy 
\begin{equation}\label{SBoltzmann}
S_{B}(x, t) = k_B \ln W(x, t),
\end{equation}
where $W(x,t)$ is the volume of the macrostate occupied by microstate $x$ at time $t$, $S_{\mathrm{qB}}$ also scales with the dimensions associated with some macrostate $\nu(\psi, t)$ occupied by some pure state $\ket{\psi}$ at $t$. Defining $S_{\mathrm{qB}}$ starts with a \textit{given} set of macroscopic quantities. For this discussion, let $\mathcal H$ denote the relevant energy shell, the subspace spanned by energy eigenstates in a chosen energy interval, holding particle number and external constraints fixed. First we \textit{assume} the existence of macroscopic observables familiar to thermodynamics and assert that they are associated with mutually commuting operators, such that we have an orthogonal decomposition of $\mathcal H$ in terms of macroscopic states $\nu$, carving out what we may call macro-spaces of $\mathcal H$. This decomposition enables us to define $S_{\mathrm{qB}}$:
\begin{equation}\label{boltzmannentropy}
\mathcal H=\bigoplus_\nu\mathcal H_\nu,
\qquad d_\nu=\dim\mathcal H_\nu,
\qquad S_{\mathrm{qB}}(\nu)=k_B\ln d_\nu.
\end{equation}
Each $\mathcal H_\nu$ contains the possible microscopic realizations of an associated macroscopic state, where $d_\nu=\dim\mathcal H_\nu$ is the dimension of this macro-space, just like how phase points realize some macrostate and the Liouville measure counts the macrostate volume in CSM. 

But it is important to be clear about how $S_{\mathrm qB}$ and $S_{\mathrm{vN}}$ of the maximally mixed state introduced earlier differ, despite occasional claims that they are formally the same. The quantum Boltzmann entropy $S_{\mathrm qB}$ is a \textit{function of a precise pure state} evolving unitarily (just as $S_{B}$ is a function of a precise microstate in CSM).\footnote{Note a subtlety. On \citet{Chen2022HumeanUnification}'s approach, mixed states can also be microstates. \citet{GoldsteinEtAl2020Entropy} allow for this but prefer pure states as microstates for `Boltzmannian' reasons, as we will return to below in \S3.}
 That pure state tells us the macro-space $\mathcal H_\nu$ in which it is overwhelmingly concentrated, such that $S_{\mathrm{qB}}(\nu) = S_{\mathrm{qB}}(\psi)$ \citep[\S3.2]{Mori_2018}, \citet[\S\S3.1, 9.1]{GoldsteinEtAl2020Entropy}. Of course, given \textit{this} pure state, $S_{\mathrm{vN}}(\psi)$ must be zero by definition. But $S_{\mathrm{qB}}$ is not zero because it is not measuring the mixedness of the microstate $\psi$: it instead measures the dimensionality $d_\nu$ of the macro-space $\mathcal H_\nu$ in which $\psi$ is overwhelmingly concentrated.
 
There is a distinctively quantum worry: unlike classical microstates, a pure state can, in general, be a superposition of components belonging to different macroscopic subspaces \citep[\S3.1]{GoldsteinEtAl2020Entropy}. One natural interpretation is that this entails a superposition of different $S_{\mathrm{qB}}$'s, each associated with one of the macro-spaces in the superposition. We return to this in \S\ref{gibbsboltzmann}.

In CSM, the classical equilibrium macrostate takes up an overwhelmingly large volume of phase space, corresponding to the highest Boltzmann entropy $S_B$. Given our set-up here, a natural analogy goes as follows. Suppose that the equilibrium subspace $\mathcal H_{\mathrm{eq}} \subseteq \mathcal H$ has dimension $d_{\mathrm{eq}}$ such that $d_{\mathrm{eq}}/d_{\mathcal H} \geq 1-\eta$, with $\eta$ extremely small -- in words, $\mathcal H_{\mathrm eq}$ has overwhelmingly large Hilbert space `volume' relative to $\mathcal{H}$. 

Let $\hat P_{\mathrm eq}$ be the projection onto $\mathcal H_{\mathrm eq}$, so that its expectation value with respect to $\psi$ is the Born probability associated with an equilibrium macrostate. Then, if the system is in thermal equilibrium, one proposed condition is that
\begin{equation}
\langle\psi|\hat P_{\mathrm{eq}}|\psi\rangle\geq1-\delta,
\qquad 0<\eta\ll\delta\ll1,
\label{eq:qsm-macro-equilibrium}
\end{equation}
where $\delta$ sets the maximum allowed Born probability for a nonequilibrium macro-outcome, i.e. what counts as `enough' probability for being in equilibrium. Of course, this condition remains indeterminate until a tolerance is specified -- one way that this condition for equilibrium is scale-relative. \eqref{eq:qsm-macro-equilibrium} is the condition of \textit{macroscopic thermal equilibrium}, or MATE \citep{GoldsteinEtAl2017MATE}, which is based on the condition of ``thermodynamic typicality'' \citep[\S 3.2]{Mori_2018}. Just as in the classical case, MATE is distinctively macroscopic, requiring that ``the equilibrium fluctuation of a macrovariable is much smaller than the mean value''; in Mori et al.'s concrete lattice systems, the usual fluctuation scalings suggest that this condition is met when system size is extremely large \citep[\S 3.7]{Mori_2018}.

Given the dominance condition $d_{\mathrm{eq}}/d_{\mathcal H}\geq1-\eta$, i.e., that the equilibrium macro-space occupies almost all of the energy shell (relative to $\eta$), an overwhelming majority of normalized pure states satisfy MATE with respect
to the uniform measure on the unit sphere in $\mathcal H$
\citep[\S4.1]{GoldsteinEtAl2017MATE}. These states are
overwhelmingly concentrated in $\mathcal H_{\mathrm{eq}}$.\footnote{Note that while \citet{GoldsteinEtAl2020Entropy} suggest such a state should be \textit{pure}, the Wentaculus approach of \citet{Chen2021-CHEQMI, Chen2024-CHETWD-2} suggests that essentially the same story can be told for the unitary dynamics of mixed states.} 

Note, however, that what we have recovered is not exactly the same as a more textbook definition of thermal equilibrium, understood \textit{dynamically} as an approximately unchanging terminal state that all (or most) arbitrary initial states will approach over time, on some timescales (as we discussed in \S\ref{subsec:equilibrium}). The fact that a randomly selected state will typically be in thermal equilibrium says little about why an \textit{a}typical state should evolve into a typical one. As \citet[\S III.A]{Deutsch2018ETH} puts it, ``in real experimental situations, the wave function is not typical." For example, if $[\hat H,\hat P_{\mathrm{eq}}]=0$, then if the system initially began out of equilibrium, it stays out of equilibrium -- further conditions on the Hamiltonian and initial state are needed.\footnote{See, e.g. \citep{GoldsteinEtAl2010NormalTypicality} for discussion.} And there are increasingly many so-called `integrable' systems which, indeed, do not appear to thermalize \citep{Mori_2018, DAlessioEtAl2016}. Thus, to go from a claim about typicality to a claim about dynamics requires us to assume that the dynamics of the system must be `right' or `TD-like': the dynamics must be able to recover thermodynamic behavior over time \citep{LAVIS2005245, Frigg2010ProbabilityBoltzmannian}. To this task we now turn. 

\subsubsection{MATE-ETH: the dynamical approach to MATE}\label{subsec:approachingMATE-ETH}

The dynamical approach to MATE provides one such answer as to why an initially nonequilibrium state evolves towards $\nu_{\mathrm{eq}}$ and spends overwhelmingly most times close to it. \citet{GoldsteinEtAl2017MATE} provide a general story for why this is the case, given the eigenstate thermalization hypothesis (ETH) in one specific form.\footnote{See also \citet{Mori_2018}.} As \citet[\S5.1]{GoldsteinEtAl2017MATE} show, a dynamical approach to MATE follows if every energy eigenstate in the chosen energy shell is sufficiently concentrated in the equilibrium macro-space:
\begin{equation}
\langle E_n|\hat P_{\mathrm{eq}}|E_n\rangle
\geq 1-\eta
\quad\text{for all }n,
\qquad 0<\eta\ll\delta \ll 1.
\end{equation}
This is what we might call \textit{strong} MATE-ETH: \textit{every} energy eigenstate satisfies MATE, but at a scale $\eta$, much smaller than the tolerance $\delta$ defining MATE above.\footnote{\citet{BiroliEtAl2010}'s distinction between strong and weak ETH lets us distinguish this \textit{strong MATE-ETH} from \textit{weak MATE-ETH}, which permits a fraction of energy eigenstates in the chosen energy shell to be exceptional nonthermal eigenstates; this fraction should vanish at the thermodynamic limit.} 

To see how MATE-ETH supports this story, consider any initial state $\ket{\psi(0)}=\sum_n c_n\ket{E_n}$ with eigenvalues $e_n$ in some energy shell, including a state initially not in MATE. What can we infer about the long-time Born probability associated with the equilibrium macro-outcome? That is, we want to know the long-time behavior of
\begin{equation}\label{dephasingmate}
    \langle\psi(t)|\hat P_{\mathrm{eq}}|\psi(t)\rangle = \sum_n |c_n|^2 P_{nn} + \sum_{m\neq n} c^*_m c_n e^{i(e_m - e_n)t/\hslash} P_{mn},
\end{equation}
where $P_{mn}=\langle E_m|\hat P_{\mathrm{eq}}|E_n\rangle$. As it turns out, under unitary evolution, the different energy components acquire different phases. Provided that the energies are non-degenerate, i.e. for all $m \neq n$, $e_m \neq e_n$, the $m \neq n$ terms in \eqref{dephasingmate} vanish when averaged over an infinitely long time,\footnote{We suggest `infinite' should be taken to be long relative to timescales of interest, subject to de-idealization.} giving
\begin{equation}
\begin{aligned}
\overline{\langle\psi(t)|\hat P_{\mathrm{eq}}|\psi(t)\rangle}
&:=\lim_{\tau\to\infty}\frac{1}{\tau}
\int_0^\tau
\langle\psi(t)|\hat P_{\mathrm{eq}}|\psi(t)\rangle\,dt\\
&=\sum_n|c_n|^2
P_{nn}\\
& = \sum_n |c_n|^2 \langle E_n|\hat P_{\mathrm{eq}}|E_n\rangle.
\end{aligned}
\end{equation}
The time-averaging leads to an instance of \textit{dephasing}: the oscillating contributions associated with different energies cancel out. In density matrix terms, the time-averaged state is diagonal in the energy basis. Now, given MATE-ETH, 
\begin{equation}
  \sum_n |c_n|^2 \langle E_n|\hat P_{\mathrm{eq}}|E_n\rangle \geq\sum_n|c_n|^2(1-\eta)
=1-\eta.
\end{equation}
Putting these results together gives
\begin{equation}\label{timeaveragemate}
    \overline{\langle\psi(t)|\hat P_{\mathrm{eq}}|\psi(t)\rangle} \geq 1-\eta
\end{equation}
In turn, the time-averaged probability for the equilibrium macro-outcome is overwhelmingly close to one, whatever the coefficients specifying the initial state.

But why does this imply that the system spends most times in thermal equilibrium if MATE-ETH is true? Crucially, $\langle\psi(t)|\hat P_{\mathrm{eq}}|\psi(t)\rangle$ is bounded between 0 and 1. If it were to be significantly below one for most times, the time average $\overline{\langle\psi(t)|\hat P_{\mathrm{eq}}|\psi(t)\rangle}$ could not be close to one. Thus, the equilibrium macro-outcome is associated with overwhelming Born probability for most times. More precisely, whenever the system fails the MATE condition, its probability for a nonequilibrium macro-outcome exceeds $\delta$ given \eqref{eq:qsm-macro-equilibrium}. Since the time average of this probability is at most $\eta$ given \eqref{timeaveragemate}, the fraction of time spent outside MATE in the long run is at most $\eta/\delta$, which is extremely small since $\eta \ll \delta$. Thus if MATE-ETH holds, every initial state -- including one initially far from MATE with low $S_{qB}$ -- will be in MATE, and have high $S_{qB}$, for overwhelmingly most times when $\eta/\delta\ll1$.\footnote{This argument, however, has its limits: for instance, it only concerns asymptotic timescales. This leaves relaxation times and fluctuation rates as open questions. See \citet{igelspacher2026increaseboltzmannentropyclosed} for recent results for how $S_{qB}$ increases over time; these involve finer-grained timescales and master equations which may better answer such worries.} This story then provides a bridge from kinematic typicality to \textit{dynamical typicality} in explaining why systems out of thermal equilibrium dynamically approach MATE over time \citep{Frigg2009Typicality,FriggWerndl2012Typicality}.

\subsection{QSM: the sub-system approach} \label{sub-systemapproach}

A more common approach to QSM in physics practice employs what might instead be called a \textit{sub-system} approach. This retains our earlier focus on $S_{\mathrm{vN}}$ but applies it at the level of small \textit{sub-systems} which may or may not be evolving unitarily under their respective Hamiltonians, especially sub-systems which are interacting -- and entangled -- with their environment. Especially given the increasing focus on the study and manipulation of small, open, systems in QSM,\footnote{See especially \citet{Cuffaro2024, CH2026}.} the sub-system approach provides a distinctive perspective for studying QSM.

To see how this approach avoids the problem of a stationary $S_{\mathrm{vN}}$ (and a failure to track thermodynamic behavior), write $\mathcal H=\mathcal H^S\otimes\mathcal H_{B}$, where, again, $S$ is the system of interest and $B$ the environment. Although the composite evolves unitarily so that $\Delta S^{S+B}_{vN} = 0$ over time, one crucial insight is that its reduced state 
\begin{equation}
\hat\rho^S(t)=\operatorname{Tr}_{B}\!\left(
 e^{-i\hat Ht/\hslash}\hat\rho(0)e^{i\hat Ht/\hslash}
\right)
\end{equation}
need \textit{not} remain stationary. In particular, if there are \textit{interactions} between $S$ and $B$, they can play a dynamical role by changing $\hat\rho^S(t)$'s eigenvalues over time, and hence $S_{vN}(\hat\rho^S(t))$. Even when the total state, e.g., the state of $S+B$, is pure, $S_{vN}(\hat\rho^S(t))$ may be non-zero. In that case, $S_{vN}(\hat\rho^S(t))$ equals the bipartite \textit{entanglement entropy} of $S$ with $B$, which measures their entanglement \citep[\S3.6]{Mori_2018}:\footnote{A state of a system can have non-zero von Neumann entropy without entanglement with an environment if, for instance, it is a proper mixed state. But the von Neumann entropy of any improper mixed state (of a total pure state), for a sub-system entangled with other sub-systems, just is its entanglement entropy.}
\begin{equation}
S^S_{\mathrm{ent}}=S_{\mathrm{vN}}(\hat\rho^S).
\end{equation}
This connects with our earlier preferred picture of the reduced density matrix as a physical state of a sub-system, obtained from tracing out the environment. From this perspective, $S_{\mathrm{vN}}$ -- and its increase -- tracks how much entanglement there is between the two systems as a result of mutual interaction. The interaction also sets a relevant \textit{timescale}: when the interaction can be neglected over the timescale considered, \(S\) evolves approximately unitarily, so its $S_{\mathrm{vN}}$ remains approximately constant. On this view, increasing entanglement is the physical source of increasing sub-system entropy -- something that is not mentioned at all from the perspective of $S_{qB}$. 

\subsubsection{Canonical typicality and MITE.} 

\noindent Just as we have defined MATE in relation to thermodynamic typicality, we can also introduce \textit{microscopic thermal equilibrium} or MITE by appealing to a family of results surrounding so-called `canonical typicality' (\citealt{GoldsteinEtAl2017MATE},  \citealt[\S3.5-3.6]{Mori_2018}). These results all tell us, roughly, the remarkable result that for a small enough sub-system of a larger isolated system, for most pure states associated with this larger system, the sub-system's reduced density matrix is approximately canonical, i.e. can be approximated by a Gibbs state. 

Let us first say a little more carefully what a \textit{microcanonical} distribution is. Start by considering a hypothetical microcanonical distribution of a composite system $S + B$, associated with the projection onto a subspace of $\mathcal H^{S + B}$ with equal weights on the $D$ energy eigenstates in a chosen energy window: 
\begin{equation}
\hat\rho^{S+B}_{\mathrm{mc}}=\frac{\hat P^{S+B}_{\mathrm{mc}}}{D},
\qquad
\hat P^{S+B}_{\mathrm{mc}}=\sum_{e_n\in(e-\Delta e,e]}
\ket{E_n}\bra{E_n}.
\end{equation}
That is, in this subspace the quantum state assigns equal probability to each $n$\textsuperscript{th} energy eigenstate in some energy shell $[e-\Delta e, e]$. Then, if $S + B$ were to be in such a state, $S$'s reduced state would be  $\hat\rho^S_{\mathrm{mc}}=\operatorname{Tr}_{B}\hat\rho^{S+B}_{\mathrm{mc}}$. Under suitable conditions, including a much larger environment and negligible -- but non-vanishing -- interaction, this reduced state approximates the \textit{Gibbs state} (or canonical state) at inverse temperature $\beta$
\begin{equation}\label{Gibbsstate}
\hat\rho^S_{\mathrm{mc}} \approx \hat\rho^{S}_\beta=\frac{e^{-\beta\hat H^S}}{Z^S},
\qquad Z^S=\operatorname{Tr}_S(e^{-\beta\hat H^S}),
\qquad \beta=(k_BT)^{-1}.
\end{equation}
Here $\hat H^S$ is the sub-system Hamiltonian, $Z^S$ the associated partition function serving as normalization, and $\beta = (k_BT)^{-1}$ is associated with thermal equilibrium at positive temperature $T$. This, in turn, connects $S$'s state to usual features of thermal equilibrium.\footnote{See \citet[Ch. 14, esp. 182-183]{Gibbs1902}. It's worth noting that the microcanonical `temperature' need not always have a thermodynamic interpretation when it cannot be connected to the canonical representation this way.} 

It turns out that we do not need the energies of a total system to be microcanonically distributed, in order for a sub-system to be in a Gibbs state. Crucially, \textit{canonical typicality} shows that, for almost all pure states in the chosen energy shell, the reduced density matrix of $S$ approximates the reduced microcanonical state and, under suitable conditions, $\hat\rho^S_\beta$. Let's put this more precisely. Let $D=\dim\mathcal H^{S+B}_{\mathrm{mc}}$ be the dimension of the chosen energy shell of $S+B$, and, assuming that $\mathcal H^{S+B}_{\mathrm{mc}} \subseteq \mathcal H^{S} \otimes \mathcal H^{B}$, let $d_S=\dim\mathcal H^S$ be the dimension of the Hilbert space associated with $S$. Then, \citet{GoldsteinEtAl2006CanonicalTypicality} and \citet{PopescuShortWinter2006} establish that, when $D$ is sufficiently large compared with $d_S^2$, almost all pure states $\ket{\psi}$ in $\mathcal H^{S+B}_{\mathrm{mc}}$ satisfy the condition of \textit{canonical typicality}:
\begin{equation}
\hat\rho^S_{\psi}
=\operatorname{Tr}_{B}\ket{\psi}\bra{\psi}
\approx\operatorname{Tr}_{B}\hat\rho^{S+B}_{\mathrm{mc}}
=\hat\rho^S_{\mathrm{mc}}\approx\hat \rho^{S}_{\beta}.
\label{eq:qsm-canonical-typicality}
\end{equation}
Here `almost all' is understood relative to the uniform measure on normalized vectors, which is unitarily invariant.\footnote{Closeness between density matrices can be expressed using the \textit{trace distance}. For two density matrices $\hat\rho$ and $\hat\sigma$,
\begin{equation}
\mathscr{D}(\hat\rho,\hat\sigma)
=\frac12\|\hat\rho-\hat\sigma\|_1.
\end{equation}
This is half the sum of the absolute values of the eigenvalues of $\hat\rho-\hat\sigma$.} Importantly, this entails that, for all local operators $\hat O$ acting only on $S$, i.e., $\hat O = \hat O^S\otimes\hat 1^B$,
\begin{equation}
    \bra{\psi}\hat O \ket{\psi} \approx \langle \hat O \rangle _{mc} := \operatorname{Tr} \hat O^S\hat\rho^{S}_{mc}\approx \operatorname{Tr}\hat O^S\hat\rho^{S}_{\beta}.
\end{equation}
Canonical typicality entails that a different definition of equilibrium may hold as well. While thermodynamic typicality concerned whether a system as a whole is typically in MATE, canonical typicality entails that \textit{every relevant small sub-system at a specified scale} is also typically `thermal' in the sense of MITE. A total system is in MITE whenever its quantum state $\ket{\psi}$ satisfies: 
\begin{equation}
    \hat \rho_\psi^{S_i} \approx \hat \rho^{S_i}_{mc} \approx \hat \rho^{S_i}_\beta
\end{equation}
for every relevant sub-system $S_i$. Note that this requires a choice of length scale for carving out these sub-systems so that, again, they are small enough to approximate canonicity. If the total system is in MITE, every relevant small sub-system appears approximately thermal. Canonical typicality states that, for typical total pure states, local expectation values agree approximately with those predicted by the microcanonical distribution: as if the local state of every small sub-system were canonical, satisfying MITE.\footnote{While it seems clear that MATE does not entail MITE, whether MITE entails MATE depends on the relevant observables and their scales. \citet[\S4.3.2]{GoldsteinEtAl2017MATE} argue that MITE implies MATE
if the relevant MITE length-scales are on macroscopic length-scales, but \citet[\S3.7]{Mori_2018} observe that MITE at smaller length scales may have very little to do with macroscopic behavior and hence MATE.}

Unlike the total-system approach, which happily drew on analogies from CSM, \citet[Remark 4]{GoldsteinEtAl2017MATE} remark that ``in classical mechanics there is no analog of MITE for pure states.'' \citet[\S3.5]{Mori_2018} concur that ``the notion of MITE is of purely quantum origin.'' For a pure total state, it is only because of entanglement that reduced states are mixed. Furthermore, in classical thermodynamics we assume that there is a distinct, unique, notion of thermal equilibrium: here we see that that single concept fragments into two. How do they relate to each other, and what do they tell us about thermodynamics? That turns on open questions concerning whether and how the total-system approach relates to the sub-system approach, and how $S_{\mathrm vN}$ relates to $S_{\mathrm qB}$.

Canonical typicality is crucial for the reason that it emphasizes the scales at which we should look for the relevant equilibria, for the purposes of recovering thermodynamic behavior: we should look to a sub-system perspective. It also specifies the sort of sub-systems and the sorts of scales relevant for such a recovery, as seen above. However, because typicality results are, again, kinematical, they do not tell us how an actual sub-system $S_i$, beginning with low $S_{\mathrm{vN}}$, evolves towards $\hat \rho^{S_i}_{mc}$ and the associated equilibrium entropy under the relevant thermodynamic constraints. This is our next task.

\subsubsection{MITE-ETH: the dynamical approach to MITE}\label{subsub:MITEETH}

\noindent Suppose the sub-system began in some arbitrary $\hat \rho^S$ out of equilibrium. We need two ingredients. First, we must show that $\hat \rho^S$ approaches a stationary state, i.e. \textit{equilibrates}, and second, this stationary state is approximately $\hat \rho ^S_{mc}$, i.e. is \textit{thermal}. 

\paragraph{Dephasing} \label{sub-dephasing} Dephasing, already mentioned above, returns again to provide a general mechanism for equilibration for sub-system observables. Specifically, for such observables acting only on `small enough' parts of a total system, their expectation values remain close to stationary values for most times under the conditions on the total Hamiltonian and initial state specified below. 

Consider a local observable acting only on $S$, $\hat O=\hat O^S\otimes\hat 1^{B}$, where $\hat 1^{B}$ is the identity on environment $B$. For an initial total state $\ket{\psi(0)}=\sum_n c_n\ket{E_n}$ within some energy shell, the expectation value of $\hat O$ at time $t$ is generally
\begin{equation}
\begin{aligned}
\langle\hat O\rangle_t
&=\sum_n|c_n|^2O_{nn}
+\sum_{m\neq n}c_m^*c_n
 e^{i(E_m-E_n)t/\hslash}O_{mn},\\
O_{mn}&=\langle E_m|\hat O|E_n\rangle.
\end{aligned}
\label{eq:qsm-expectation-phases}
\end{equation}
Note, then, that \textit{all explicit time dependence occurs in the second term}, which encodes relative phases. That means that the expectation value already contains a time-independent contribution, given by the first term. To secure equilibration, we need a dynamical story for why the second term remains small enough for most times.

As with dephasing for MATE-ETH above, it turns out that relatively mundane energy conditions suffice to identify a stationary time average. For non-degenerate \textit{and non-resonant} energy levels (i.e. there are no identical energy differences between any pair of energy eigenvalues for the total system),\footnote{See \citet{ShortFarrelly2012} for a refinement of this account.} \begin{equation}
    \sum_n|c_n|^2O_{nn} = \Tr (\hat O \hat \rho_D)
\end{equation}
where $\rho_D$ is the \textit{diagonal ensemble} which is \textit{stationary}:
\begin{equation}
\overline{\hat\rho(t)}
:=\lim_{\tau\to\infty}\frac1\tau\int_0^\tau\hat\rho(t)\,dt
=\sum_n|c_n|^2\ket{E_n}\bra{E_n}
=: \hat\rho_D.
\label{eq:qsm-diagonal-ensemble}
\end{equation}
$\hat\rho_D$ is the infinite time-average of the \textit{total} density matrix (again, `infinite' should be taken to be long relative to scales of interest). In this time average, the off-diagonal terms vanish because the oscillating phase contributions cancel out. But beware: this is generally not the actual total state of the system. For the local observables considered here, the system can behave \textit{as if} its state were $\hat\rho_D$ for most times, given some conditions. 

To control deviations from this time average, we need at least one further condition on the initial state.\footnote{See also \citet{Reimann2008}.} In particular, if the total initial state has a sufficiently large effective dimension,
\begin{equation}
d_{\mathrm{eff}}=\frac{1}{\sum_n |c_n|^4},
\end{equation}
so that it has non-trivial support over enough energy eigenstates, then under suitable conditions on the energy gaps \citep{ShortFarrelly2012}, 
\begin{equation}
\overline{\left|
\langle\hat O\rangle_t-\Tr(\hat\rho_D\hat O)
\right|^2}
\leq \frac{\|\hat O\|^2}{d_{\mathrm{eff}}}.
\end{equation}
Here $\|\hat O\|$ is the operator norm, equal to the largest absolute eigenvalue of the observable $\hat O$. 
Thus, for sufficiently large $d_{\mathrm{eff}}$, the expectation value of $\hat O$ is, for most times, close to how it would behave if it were acting on a \textit{stationary} diagonal ensemble, up to fluctuations and recurrences. Furthermore, a stronger result can be given for the sub-system's state as well. If $d_S=\dim\mathcal H^S$, then under analogous energy conditions \citep[Theorem 1]{LindenEtAl2009},
\begin{equation}
\overline{
\mathscr{D}(\hat\rho^S(t),\hat\rho_D^S)
}
\leq
\frac12\sqrt{\frac{d_S^2}{d_{\mathrm{eff}}}},
\qquad
\hat\rho_D^S=\Tr_B\hat\rho_D.
\end{equation}
Hence, when $d_{\mathrm{eff}}\gg d_S^2$, the sub-system's 
reduced state $\hat\rho^S(t)$ is close to the stationary $\hat\rho_D^S$ for most times.\footnote{For more physical bounds for estimating timescales, see \citet{GarciaPintosEtAl2017Times}.} 

As promised, dephasing already explains a rather general form of equilibration: \textit{if} a sub-system started with low $S_{\mathrm vN}$ relative to $S_{\mathrm vN}(\hat \rho^S_D)$, i.e. a state of low entanglement with its environment, this sub-system can evolve towards a more mixed state with higher $S_{\mathrm vN}$ and remain close to $\hat\rho_D^S$ for most times. This already generates an arrow of time (subject to the usual issues of reversibility and recurrence, of course), without any significant assumptions about the macroscopic world or thermodynamic properties (other than the energy), unlike MATE-ETH. We return to consider this arrow alongside others in \S\ref{arrow}. 

\paragraph{MITE-ETH} In any case, the stationary state obtained via dephasing is not enough for what we traditionally mean by \textit{thermalization}, that is, the approach to \textit{thermal} equilibrium. Notably, while $\hat\rho_D$ is stationary and actual expectation values remain close to those of $\hat\rho_D$ for most times, it need not behave like familiar thermal states, such as a canonical state. What upgrades equilibration to thermalization is what one can call MITE-ETH, or, more commonly, just the ETH \citep{Srednicki1994, Deutsch1991QSM, Deutsch2018ETH}.\footnote{In what follows, the astute reader may notice that we focus mainly on the `diagonal' ETH, that is, constraints on the diagonal matrix elements of observables. This does not exhaust the usual ETH -- e.g., Srednicki's full ansatz -- which also includes an off-diagonal ansatz: 
\begin{equation}
O_{\alpha\beta}
=
O(\bar E)\delta_{\alpha\beta}
+
 e^{-S(\bar E)/2}f_O(\bar E,\omega)R_{\alpha\beta},
\end{equation}
where $\bar E=(E_\alpha+E_\beta)/2$, $\omega=E_\alpha-E_\beta$, $S(\bar E)$ is the thermodynamic entropy at mean energy $\bar E$, and $f_O$ is a smooth function. The first term on the left is the `diagonal ETH', or, what we call, simply, the ETH here. But the second term encodes another demand, that the remaining \textit{off-diagonal} parts of $O_{\alpha \beta}$ be represented in terms of $R_{\alpha\beta}$, a non-trivial physical assumption: for $\alpha \neq \beta$ it requires different pairs of energy eigenstates to relate to each other in a statistically random way with approximately zero mean and unit variance. However, as we showed above in \S\ref{sub-dephasing}, dephasing provides a simpler, more general, route to the same outcome: why and when temporal fluctuations approximately vanish. That said, Srednicki's ansatz provides more options for modelling actual systems; for example $f_O$ can be fruitfully used to model the dynamical decay of correlations, which can feed into e.g. master equation approaches (see \S \ref{sub:NZapproach}).} 

In its simplest form, ETH asserts that for generic `non-integrable' Hamiltonians and a local or few-body observable $\hat O$,\footnote{Roughly, non-integrable systems lack an extensive family of independent conserved quantities, unlike integrable systems \citep{CauxMossel2011}.}
\begin{equation}\label{ETH}
O_{\alpha\alpha}\approx O_{\mathrm{th}}(E_\alpha).
\end{equation}
Here $O_{\mathrm{th}}(E_\alpha)$ is the thermal expectation value at energy $E_\alpha$. The diagonal elements are smooth functions of energy, so their values are approximately constant across a sufficiently narrow energy shell. A more precise formulation is that every energy eigenstate in a chosen energy shell has approximately thermal reduced states (i.e. $\eta$ is very small):
\begin{equation}
\mathscr{D}(\hat\rho_n^{S_i},\hat\rho_{\mathrm{mc}}^{S_i})
\leq\eta,
\qquad 0<\eta\ll1.
\end{equation}
Here $\hat\rho_n^{S_i}$ is the reduced state of $S_i$ when the total system is in $\ket{E_n}$, and $\mathscr{D}$ is the trace distance. In the strong form of MITE-ETH, this condition holds for every $n$ and every relevant sub-system $S_i$ relative to some choice of spatial scales.\footnote{Again,
weak MITE-ETH requires this only for most energy eigenstates.}

To see how MITE-ETH supports thermalization, consider any initial state $\ket{\psi(0)}=\sum_n c_n\ket{E_n}$ within the chosen energy shell, including one whose sub-systems are initially not in thermal equilibrium. We will show that these sub-systems, which equilibrate and become stationary for most times under dephasing, \textit{will} approximately thermalize given strong MITE-ETH. Recall, given dephasing, that relevant local observables behave for most times as if the
total state were the diagonal ensemble $\hat\rho_D$. Then, for any sub-system $S_i$,
\begin{equation}
\hat\rho_D^{S_i}
=
\sum_n |c_n|^2\hat\rho_n^{S_i}.
\end{equation}
Now, given MITE-ETH, every $\hat\rho_n^{S_i}$ is close to $\hat\rho_{\mathrm{mc}}^{S_i}$ (up to $\eta$). Given the convexity of the trace distance, it follows that
\begin{equation}\label{MITEresult}
\begin{aligned}
\mathscr{D}(\hat\rho_D^{S_i},\hat\rho_{\mathrm{mc}}^{S_i})
&=
\mathscr{D}\!\left(
\sum_n|c_n|^2\hat\rho_n^{S_i},
\hat\rho_{\mathrm{mc}}^{S_i}
\right)\\
&\leq
\sum_n|c_n|^2
\mathscr{D}(\hat\rho_n^{S_i},\hat\rho_{\mathrm{mc}}^{S_i})\\
&\leq
\sum_n|c_n|^2\eta
=\eta.
\end{aligned}
\end{equation}
To connect this result to the actual sub-system state, note that $\mathscr{D}$ satisfies the triangle inequality $\mathscr{D}(A, C) \leq \mathscr{D}(A, B) + \mathscr{D}(B, C)$. Given \eqref{MITEresult}, it follows that:
\begin{equation}
\mathscr{D}(\hat\rho^{S_i}(t),\hat\rho_{\mathrm{mc}}^{S_i})
\leq
\mathscr{D}(\hat\rho^{S_i}(t),\hat\rho_D^{S_i})+\eta.
\end{equation}
$\mathscr{D}(\hat\rho^{S_i}(t),\hat\rho_D^{S_i})$ is small for most times given our earlier equilibration conditions, while MITE-ETH makes $\eta$ small. Together, these establish approximately thermal behavior for the sub-system of interest for most times.

As we can see, the story for thermalization of a sub-system comes in two parts: a condition on the diagonal matrix elements of local observables in the total energy basis (MITE-ETH), and conditions under which the off-diagonal contributions to their expectation values remain small for most times, as in the dephasing argument above or an off-diagonal ETH ansatz such as \citet{Srednicki_1999}'s. Given these two pieces of the puzzle, local expectation values will agree approximately with their microcanonical values for most
times. Under suitable conditions, these also agree approximately with those of a Gibbs state for small enough sub-systems:\footnote{Note that the microcanonical-to-canonical approximation just invoked is highly non-trivial in the quantum domain. See \citet{BrandaoCramer2015} for discussion. See \citet{Tasaki2018LocalEquivalence} for a proof in special cases.}
\begin{equation}
\qquad \Tr(\hat\rho^S_D\hat O^S)
\approx
\Tr(\hat\rho^S_{\mathrm{mc}}\hat O^S)
\approx
\Tr(\hat\rho^S_\beta \hat O^S).
\end{equation} 
Thus, when we consider only local or few-body observables, dephasing and MITE-ETH give us reason to think that, under the conditions above, sub-systems starting with $S_{\mathrm{vN}}$ below its equilibrium value will equilibrate and thermalize, with higher $S_{\mathrm{vN}}$ for most times. 

\subsubsection{MITE-ETH and the Nakajima-Zwanzig framework}\label{sub:NZapproach}

As in CSM, an alternative route to explaining the thermalization of sub-systems is to understand when their dynamics becomes effectively autonomous given a suitably coarse-grained, local, and statistical description. The quantum Nakajima-Zwanzig (NZ) framework illustrates how this alternative route works.\footnote{For an introduction, see e.g., \citep{GonzalezBallestero2024Projector}.} In particular, extending the classical Mori-Zwanzig framework \citep{Robertson2020CoarseGraining, teVrugt2022ProbabilityIrreversibility} into the quantum domain, the NZ framework provides a general recipe for deriving an irreversible dynamical equation for a sub-system’s state from the exact unitary dynamics of some total system including its environment. When the environment is in a specific coarse-grained state, the thermal state, and interacts appropriately with a sub-system, these equations track the sub-system's irreversible relaxation towards thermal equilibrium with the environment. For an initial sub-system state whose $S_{\mathrm{vN}}$ is lower than that of the equilibrium state, this relaxation entails a net increase in $S_{\mathrm{vN}}$. 

Consider a sub-system $S$ weakly interacting with a much larger environment $B$, with fixed joint Hamiltonian $\hat H=\hat H^S+\hat H_B+\lambda\hat V$, where $\hat V$ represents the interaction and $\lambda$ sets its strength. In practice, we are often only concerned with the state of this sub-system, $\hat\rho^S(t)=\operatorname{Tr}_B\hat\rho(t)$, and the environmental influences relevant to its evolution, rather than the complete joint state $\hat\rho(t)$.

To understand how $\hat\rho^S(t)$ evolves in relation to the environment, we introduce a fixed reference density operator $\hat\sigma^B$ on the environment's Hilbert space. A common choice is a thermal Gibbs state at temperature $T$ which is stationary under the uncoupled Hamiltonian $\hat H_B$.\footnote{In practice, and to emphasize scale-relativity, the expectation values of the relevant environmental observables are \textit{approximately stable} for the timescales of interest.} Then, define
\begin{equation}
\operatorname{P}_{cg}\hat\rho
=
(\operatorname{Tr}_B\hat\rho)\otimes\hat\sigma^B,
\qquad
\operatorname{Q}_{cg}=1-\operatorname{P}_{cg}.
\end{equation}
Here $\operatorname{P}_{cg}$ acts on operators, and $1$ is the identity map for operators. $\operatorname{P}_{cg}\hat\rho$ tracks the \textit{relevant} degrees of freedom -- essentially replacing the original joint state with a product state which leaves  the reduced state of $S$ unchanged. $\operatorname{Q}_{cg}\hat\rho$ accordingly tracks \textit{irrelevant} ones: these include both correlations between $S$ and $B$, and deviations of the actual environment from $\hat\sigma^B$. 

In terms of these projections, we can exactly rewrite $\hat \rho$ as:
\begin{equation}
\hat\rho
=
\operatorname{P}_{cg}\hat\rho
+
\operatorname{Q}_{cg}\hat\rho.
\end{equation}
Taking the partial trace over $B$ gives the reduced state of $S$, by tracing over all correlations between $S$ and $B$. If the total state is pure and $S_{\mathrm{vN}}(\hat\rho^S)$ increases, this increase reflects increasing entanglement between $S$ and $B$, as we saw above in \S\ref{sub-systemapproach}. Note that this connection between state reduction and entanglement gives ``coarse-graining'' a new physical meaning which it did not have in CSM. 

In terms of $\operatorname{P}_{cg}$ and $\operatorname{Q}_{cg}$, the equation of motion for $\hat\rho$ can be exactly rewritten in the NZ framework as a ``\textit{pre-master equation}'' -- the Nakajima-Zwanzig equation. Using the von Neumann equation with the above Hamiltonian, $\mathcal{L}\hat\rho=-i[\hat H,\hat\rho]/\hslash$, we obtain
\begin{equation}
\frac{d}{dt}\,\operatorname{P}_{cg}\hat\rho(t) \;=\; \operatorname{P}_{cg}\mathcal{L}\,\operatorname{P}_{cg}\hat\rho(t) \;+\;
\int_{t_0}^{t} \mathcal{K}(t-s)\,\operatorname{P}_{cg}\hat\rho(s)\,ds \;+\; \mathcal{I}(t)\,\operatorname{Q}_{cg}\hat\rho(t_0).
\label{eq:NZ-equation}
\end{equation}
The first term on the right says how $\hat \rho^S$ would change, given the sub-system's own Hamiltonian plus mean interactions with $\hat \sigma^B$. The second term is the ``memory'' term, with $\mathcal{K}(t-s)$ the ``memory kernel'' encoding how earlier interactions with $B$ continue to affect $S$'s dynamics. Finally, the last term encodes initial conditions, notably initial correlations between $S$ and $B$, as well as initial differences between the actual state of $B$ and the reference state $\hat\sigma^B$.

To turn the exact equation into an autonomous master equation, further physical conditions must be satisfied, providing finer-grained control over the scales at which autonomy is assured. First, the last term should vanish or become negligible, for example if the initial total state is $\hat\rho(t_0)=\hat\rho^S(t_0)\otimes\hat\sigma^B$, or sufficiently close to it. Second, weak coupling permits a perturbative expansion of $\mathcal K(t-s)$ in powers of $\lambda$, with which we can understand the timescales over which environmental correlations decay. If their decay time is much shorter than $S$'s relaxation time, then $S$'s future evolution can be approximated without tracking its earlier states explicitly. This, finally, justifies the \textit{Markovian approximation}: $S$'s ``memory'' of initial and earlier conditions becomes irrelevant over short times relative to $S$'s relaxation time. Its present state alone suffices to specify its future evolution. To the extent that these conditions hold, we obtain the \textit{master equation}:
\begin{equation}
\frac{d}{dt}\,\operatorname{P}_{cg}\hat\rho(t)\,\approx\, \mathcal D\,\operatorname{P}_{cg}\hat\rho(t)
\end{equation}
with $\mathcal D$ the effective coarse-grained generator. The sub-system, in turn, can be effectively described in terms of autonomous dynamics; its future state depends only on its own present state \citep{Robertson2020CoarseGraining, Wallace2021probabilityirreversibilitymodernstatistical}: thereafter, evolving the full $\hat \rho$ and then tracing out $B$ will approximately agree with evolving $\hat \rho^S$ directly.\footnote{But note that timescales matter: in practice, this autonomy lasts only up to times at which neglected interaction terms or environmental memory become dynamically relevant, or the relevant environmental properties change appreciably.} 

However, we have not yet said how the master equation drives \textit{thermalization}. The ETH can help explain that as well, in particular, the conditions under which the environment can act as a thermal bath for $S$. Most notably, \citet[\S III.A]{ODonovanEtAl2025ETHMasterEquation} address this question for a chaotic environment initially in a single pure energy eigenstate, applying MITE-ETH to the environmental operators (in the eigenbasis of $\hat H_B$) through which the sub-system interacts with the environment: the insight is that, for local interactions, $S$ should only couple to a small part of $B$; given MITE-ETH, the reduced state for \textit{this} part can be approximately thermal even when the environmental eigenstate is pure. They employ a particular off-diagonal ETH ansatz \citep{Srednicki_1999} to calculate environmental correlations over time. Given weak coupling and on suitable timescales, these environmental correlations fix the ``memory kernel'' and also the transition rates (i.e., the rates of transitions between sub-system energy levels). Furthermore, under these approximations, the transition rates satisfy \textit{local detailed balance},\footnote{Here it means that upward and downward transition rates have the appropriate thermal ratio.} making $\hat\rho^S_\beta$ stationary at the temperature associated with the environment's energy. The master equation also constrains what sort of couplings are required for $S$ to approach this state. Complementing our earlier MITE-ETH account, these results provide
more detailed control over the conditions and timescales on which sub-systems approach thermal equilibrium.  

\subsection{The explanatory roles of the ETH}

The preceding discussions relied heavily on ETH-like behavior across the total-system and sub-system approaches. However, ETH-type conditions are not proven in general from the basic laws of quantum mechanics. Is that a problem for explaining equilibration? 

Here is one way to understand this situation. Certainly, explanations of quantum thermalization from ETH and auxiliary assumptions are conditional derivations based on an ansatz: \textit{if ETH holds}, along with auxiliary assumptions, the above thermalization results  would follow. But what reasons do we have for believing that ETH holds? The reasons come from the very success of the explanations we do obtain: they provide justification for believing that ETH -- in general -- should apply to (non-integrable) quantum systems. These conditional explanations offer the best available explanations of observed thermal behavior: that is, the inference to ETH is not a deductive one to be secured via a proof, but an \textit{abductive inference} (in the sense associated with \citet{Harman1965-HARTIT-2,Lipton2003-LIPITT-3}).\footnote{See also \citet{sep-abduction}.} 

There are also background theoretical reasons to think that ETH is the best thing on the market: for example, in examining various alternatives to ETH as a general ansatz, \citet[4-5]{Rigol2012alternatives} highlight how these alternatives turn out to depend on ETH as well, leading them to conclude that ``[t]hese results further support the fundamental role of ETH in thermal behavior of quantum many-body systems.'' Furthermore, a belief in the validity and continuity of thermodynamics even as we move from CSM to QSM -- at least in \textit{some} sense  (see \S\ref{kinds} below) -- provides further motivation to accept ETH: \citet{Deutsch1991QSM}'s random-matrix construction and ETH proposal were motivated by considerations of interacting classical gases, while \citet{Srednicki1994} employed Berry’s conjecture about the statistical form of energy eigenfunctions in classically chaotic systems, resulting in his well-known ETH ansatz. Finally, ETH is supported by increasingly common observational/numerical evidence for thermal-like behavior even in small systems (e.g. \citep{RigolEtAl2008ETH, KaufmanEtAl2016}). 

These all come together to support ETH, and its auxiliary assumptions, as an explanatory framework for thermalization in a wide range of systems. Furthermore, \textit{even when it doesn't apply}, ETH can still provide an anchor for us to understand even \textit{non-thermalizing} systems in terms of generalized ETH conditions that incorporate additional conserved quantities \citep{RigolEtAl2007GGE, CassidyEtAl2011}.\footnote{\label{fn:scales}Although ETH is generally expected for generic non-integrable systems, phenomena like quantum many-body scars can produce exceptional nonthermal eigenstates even in otherwise thermalizing systems \citep{TurnerEtAl2018Scars}. Many-body localization, where local properties can retain memory of the initial state instead of thermalizing, is another distinct counter-example to ETH-like thermalization \citep{AbaninEtAl2019MBL}. However, exactly integrable systems can instead \textit{equilibrate} locally -- without thermalizing -- to the so-called generalized Gibbs ensembles (GGEs), with additional conserved quantities retaining memory of the initial state beyond its energy \citep{RigolEtAl2007GGE}. Importantly, the existence of near-integrable systems sharpens the role of timescales in the quantum context: approximately conserved quantities can lead instead to generalized equilibration to so-called `prethermal' states described approximately by GGEs for long times; furthermore, if the full Hamiltonian is non-integrable, ordinary thermalization may \textit{also} occur, albeit on much longer timescales \citep{BertiniEtAl2015Prethermalization,Mori_2018}.} 

\subsection{Summary}

This concludes our brief tour into the foundations of QSM. Given the sheer volume of work in QSM, we unfortunately cannot provide a comprehensive overview here: for instance, we won't discuss recent work in thermodynamic resource theories and their interpretation \citep{HorodeckiOppenheim2013, BrandaoEtAl2015SecondLaws, Lostaglio2019ResourceTheory, Wallace2014ThermodynamicsControlTheory, MYRVOLD2011237}. Nonetheless, we hope that the above can serve as a helpful entry point for those interested in studying QSM and its philosophical foundations. In what follows, we'll pick up on three philosophical threads in the tangle of QSM.

\section{The Gibbsian and the Boltzmannian Approaches}\label{gibbsboltzmann}

A central debate in the foundations of CSM is between the Gibbsian and Boltzmannian approaches. The two sides differ on how to characterize statistical-mechanical systems, how to define key concepts like entropy, equilibrium, and fluctuation, and accordingly how to account for the second law of thermodynamics and the approach to equilibrium. Importantly, they disagree on whether the physical state of an individual system and its thermodynamic properties can be characterized by probability distributions over possible microstates of the system. The Gibbsian approach is widely used by working physicists. Some Boltzmannians acknowledge that it is calculationally useful but argue that it is conceptually problematic,\footnote{See, e.g., \cite{callender1999reducing}.} and treat it as merely a mathematical tool\footnote{See, e.g., \cite{GoldsteinEtAl2020Entropy}.} (or an effective theory at best\footnote{See \cite{Frigg2019-FRISMA-3}.}). The Boltzmannian approach, on the other hand, is defended as being conceptually clear, but criticized for its limited applicability.\footnote{See \cite{Wallace2020-Gibbs, Guo2026}.}

The Boltzmannian approach takes the object of study of statistical mechanics to be individual systems. In the classical setup, each individual system has an actual microstate, which is represented by a point in phase space. Each microstate corresponds to a macrostate, which is specified by macroscopic variables (such as local temperature and pressure) and represented by a region in phase space. The Boltzmannian notions of entropy and equilibrium are defined in terms of macrostates: The Boltzmann entropy is given by (\ref{SBoltzmann}). The equilibrium state is defined as the macrostate that has the maximum Boltzmann entropy among all macrostates at the same energy. For familiar macroscopic systems, the equilibrium macrostate occupies the overwhelming phase-space volume compatible with the specified energy and other constraints.\footnote{See, e.g.,  \citet{Albert2000,Goldstein2001,frigg2023foundations}.}

Importantly, entropy and equilibrium in the Boltzmannian approach are understood as categorical properties of \textit{individual} systems. Categorical means it is about how the system actually is, rather than about possible ways of how the system might be. Probability used in statistical mechanics is understood by Boltzmannians as typicality measures, frequencies,\footnote{See, e.g., \cite{GoldsteinEtAl2020Entropy}.} or probability distributions over initial conditions.\footnote{See, e.g., \cite{Albert2000}.}

By contrast, entropy and equilibrium in the Gibbsian approach are defined in terms of ensembles or probability distributions over possible states of the system. In the classical setup, the Gibbs entropy is given by
\begin{equation}
S_G(\rho)=-k_B\int\rho(x)\ln\rho(x)\,dx,
\end{equation}
where the integral is over phase space and $dx$ is the Liouville volume element. A system is at equilibrium if its probability distribution is invariant in time. There is also a weaker notion of equilibrium: given a chosen set measurable macrovariables, the system is at equilibrium if their expectation values are invariant in time.\footnote{\cite{Wallace2025BareProbabilism} calls the former notion \textit{exact statistical equilibrium} and the latter \textit{statistical macroequilibrium}.} Either way, in contrast to the Boltzmannian approach, probability here is taken to be a feature of the system, its physical state. To describe and make predictions about individual thermodynamic systems, the values of other thermodynamic variables (such as temperature or pressure) are usually calculated by phase averages, i.e., averages over phase space weighted by the probability distribution.\footnote{For details and discussions, see, e.g., \citet{myrvold2021beyond, Wallace2020-Gibbs, Wallace2025BareProbabilism}.}


This debate intersects with the discussion on how probability in statistical mechanics should be interpreted. The Gibbsian approach is sometimes associated with the view that probability is epistemic or subjective, representing our ignorance of the actual state of the system.\footnote{See, e.g., \citet{GoldsteinEtAl2020Entropy, myrvold2021beyond}.} A classical objection against this view is that the explanation of thermodynamic behaviors, such as why ice melts and coffee gets cold, cannot possibly have anything to do with what we know or do not know about the system; if probability distributions are essential to such explanations, they thus cannot be interpreted as epistemic or subjective. The Gibbsian approach is consequently criticized for treating probability as subjective. However, although probability distributions play an essential role in the Gibbsian approach, it is an orthogonal issue of how to interpret them, and there is nothing in the Gibbsian approach that requires probability be treated as subjective \citep{Wallace2020-Gibbs, Wallace2025BareProbabilism}.

How do the Boltzmannian and Gibbsian approaches play out in QSM? Unlike in CSM, there has not been much literature on fully articulating or systematically defending either approach. We can get a clue that these two remain distinct approaches in the context of quantum mechanics and what each looks like from \cite{GoldsteinEtAl2017MATE, GoldsteinEtAl2020Entropy} and \cite{Wallace2020-Gibbs, Wallace2025BareProbabilism}.\footnote{One might say that the distinction between the Boltzmannian and the Gibbsian approaches roughly tracks the distinction between the total-system and sub-system approaches introduced in $\S$\ref{totalsystemapproach} and $\S$\ref{sub-systemapproach}. But this is not apparent: \citet[\S3.3]{GoldsteinEtAl2020Entropy} assert, for instance, that ``there are two individualist notions of thermal equilibrium in quantum mechanics'', namely, MATE for total systems and MITE for sub-systems. That is, both of them are deemed Boltzmannian on Goldstein's view. Moreover, quite independent of whether one is Boltzmannian or Gibbsian, one can adopt either the total-system or sub-system perspective for suitable modeling purposes: nothing in what we say in \S \ref{QSMformalism} requires that one be Boltzmannian or Gibbsian in this section.}

Translating the Gibbsian approach from classical to quantum is fairly straightforward. Similar to the classical case, the Gibbsian approach is a conceptual reconstruction of what is introduced in textbooks on QSM and used by working physicists. We replace the classical probability distribution over phase space by a density matrix $\hat \rho$ acting on Hilbert space. A system is characterized by a quantum state (pure or mixed) on its Hilbert space. Entropy and equilibrium are defined in terms of density matrices: The quantum Gibbs entropy is given by (\ref{SvonNeumann}) in \S \ref{subsec:QSM}, which is also called the von Neumann entropy. It is the entanglement entropy when applied to the reduced state of a subsystem whose total system is in a pure state. There are two different notions of equilibrium in play: One is that the density matrix is invariant over time, and the other is that the expectation values of some class of quantum observables are approximately invariant in time.\footnote{See, e.g., \cite{Short2011}; \cite{DAlessioEtAl2016}.} An isolated system starting from a non-equilibrium state cannot approach equilibrium in the first sense (under unitary evolution), but can approach equilibrium in the second sense.\footnote{The distinction between the two notions of equilibrium here tracks what \cite{Wallace2025BareProbabilism} calls \textit{exact statistical equilibrium} and \textit{statistical macroequilibrium}.} One important case of invariant density matrix is the Gibbs state,\footnote{See, e.g., \cite{feynman2018statistical}; \cite{GogolinEisert2016}.} but it does not mean that the system has to be in a Gibbs state to equilibrate.

Setting up the Boltzmannian approach in QSM is less straightforward. In fact, some Boltzmannians like \citet[46 \& 52]{frigg2023foundations} acknowledge that the Boltzmannian approach lacks a quantum version, and they find this ``a significant lacuna'': Although there are some early steps taken to formulate one, those have not yet resulted in ``a comprehensive and widely accepted formulation'', and Boltzmannian QSM ``remains an understudied topic''. By contrast, Frigg and Werndl note, the Gibbsian approach does not face the same problem and in fact has a well-developed quantum version that is successful and ``a cornerstone of the practice of the discipline'' (\textit{ibid.}). 

\cite{GoldsteinEtAl2020Entropy}, on the other hand, claim that much of their discussions on the Boltzmannian approach and issues of the Gibbsian approach ``in the classical setting re-appears mutatis mutandis in the quantum case''. Their program involves preserving the core ideas of the Boltzmannian approach: Entropy and equilibrium are supposed to be categorical properties of individual systems to provide microphysical underpinnings for thermodynamics. The quantum analogue of the Boltzmann entropy is given by \eqref{boltzmannentropy}, and ``the more immediate concept of thermal equilibrium'' is MATE, not MITE \citep{GoldsteinEtAl2017MATE}. Moreover, similar to the classical case where the explanation for why systems tend to approach equilibrium relies on the fact that the equilibrium macrostate overwhelmingly dominates the accessible phase space (plus constraints on the dynamics), the explanation for why systems tend to approach MATE relies on the fact that the equilibrium macro-space overwhelmingly dominates the accessible Hilbert space (plus some constraints on the dynamics so that the system evolves into such equilibrium macro-spaces); see $\S$\ref{totalsystemapproach} for details.

While the debate between the Gibbsian and Boltzmannian approaches has not yet fully carried out in QSM, many of the ingredients for a quantum version seem to be readily available. On the Gibbsian side, \cite{maroney2008physicalbasis} argues that ``the Gibbs-von Neumann entropy is the appropriate statistical mechanical generalisation of the thermodynamic entropy, for macroscopic and microscopic systems, whether in thermal equilibrium or not.''\footnote{See also \citet{Myrvold2020Science}.} \cite{Robertson2022-ROBISO-2} argues that the Gibbs entropy plays the functional role that the thermodynamic entropy plays, especially since it is not vulnerable to the Boltzmannian ensemblist objection in QSM (we will discuss this objection later in this section). On the Boltzmannian side, \cite{GoldsteinEtAl2020Entropy} argue that the Boltzmann entropy ``yields the correct value of thermodynamic entropy'' and is the quantum statistical mechanical analogue of thermodynamic entropy, whereas the von Neumann entropy and entanglement entropy are not. (In particular, the von Neumann entropy is zero and thus does not increase for pure states, and the entanglement entropy may give wrong values for general non-equilibrium systems and is not always an extensive quantity unlike thermodynamic entropy.) Moreover, they argue that the individualist Boltzmannian concept of equilibrium is supported by the recent works on thermalization of closed quantum systems (\textit{ibid.}). 

Accordingly, the Boltzmannians and the Gibbsians would disagree on the underlying reasons why thermodynamic entropy increases. So far, we can see that some Boltzmannians like \citet[\S3.2]{GoldsteinEtAl2020Entropy} consider the reason why the quantum Boltzmann entropy tends to increase to be very different from why the von Neumann entropy of the reduced density matrix increases. The latter usually involves entanglement: the system interacts with the environment, becomes entangled, and evolves from a pure state to a mixed state. The reason why the Boltzmann entropy of a non-isolated system increases is the same as the reason why the Boltzmann entropy of an isolated system in a pure state increases: it does not require entanglement but relies on the fact of the Hilbert space that the equilibrium macro-space is overwhelmingly larger (as mentioned earlier in this section).

Like in the classical case, such a debate would likely concern how to understand entropy, equilibrium, and fluctuation as well as how to account for the second law of thermodynamics and the approach to equilibrium. However, the focus of the debate in QSM might shift from the classical setting, and the disagreements between the two approaches could become more subtle. To see how, we will highlight two important differences between classical mechanics and quantum mechanics that matter for the Gibbsian-vs.-Boltzmannian debate.

First, in quantum mechanics, there is no simple analogue of an actual, individual microstate as a point in phase space that lies in exactly one macrostate. The most natural analogue is a pure state, but a pure state is generally a non-trivial superposition of components defined across macro-spaces of Hilbert space. Thus, unlike a classical microstate, a pure state generally does not lie in exactly one macrostate. That means there is no uncontroversial fact of the matter about which macrostate the system is in.\footnote{This is closely related to the measurement problem, which addresses how to associate definite macroscopic properties to quantum systems in superposition.} 

Here is where interpretations of quantum mechanics make a difference.\footnote{See, e.g., \citet{Maudlin2019-MAUPOP-3} for an overview of these interpretations.} For Boltzmannians who are also Bohmians, the particle configuration is such that the system does lie in exactly one macrostate. For example, the analogue of a point in phase space would be the pair of the system's wavefunction and its configuration (actual particle positions); this pair usually selects one of the macrostates. The actual entropy value then is the entropy of the macrostate selected by the Bohmian configuration \citep{GoldsteinEtAl2020Entropy}. For Everettians, each branch has a definite macrostate; the entropy of the system has different values in different branches. For collapse theories, the dynamics is not unitary, and the system collapses stochastically into one of the definite states, so the problem doesn't arise in the first place.

Second, unlike in classical mechanics, probability plays an essential role in quantum mechanics. This naturally raises the question of how quantum probability is related to the probability used in statistical mechanics. This is not an aspect of the debate between the Gibbsian and the Boltzmannian approaches in CSM. Since how to interpret quantum probability depends on one's preferred solution to the measurement problem, the two approaches approaches can no longer be assessed independently of that solution.

Moreover, while probabilistic outcomes can be extracted from reduced density matrices of subsystems (such as the Gibbs state) used in QSM via the Born rule, how to interpret reduced density matrices is not the same issue as how to interpret probability distributions in CSM. This complicates how we draw the distinction between the Gibbsian and the Boltzmannian approaches. As mentioned in \S\ref{subsec:QSM}, if a system is entangled, its state is an improper mixture. It is the reduced density matrix obtained from a pure state of the total system (that is, the system and its environment jointly have a single pure state). Although a reduced density matrix can have the formal structure of a probability distribution, it need not be interpreted as a probability distribution, or a statistical mixture, over possible states in which the system might be. It need not be the case that the system really has some actual state from a set of possible states, and we just do not know which one the system is in. That is to say, crucially, a reduced density matrix need not be interpreted as epistemic or representing ignorance about which pure state the system really is in.\footnote{See \citet{RobertsonPrunkl2023Subjective, Wallace2025BareProbabilism}.} Furthermore, unlike a probability distribution in CSM, a reduced density matrix can be considered a complete description of the \textit{individual} (sub)system. Thus, Boltzmannians like \citet[\S3.2]{GoldsteinEtAl2020Entropy} need not resist the use of a reduced density matrix to characterize an actual individual system in the way in which they resist the use of a probability distribution in CSM.

Consequently, the classical contrast between a point in phase space and a probability distribution over phase space has no straightforward quantum analogue, and the distinction between individual states and statistical distributions over possible states becomes blurry in quantum mechanics. As \cite{Wallace2020-Gibbs} points out,
\begin{quote}
a hypothetical `Gibbsian' quantum statistical mechanics works with density operators \textit{understood as probability distributions over mixed states}; a `Boltzmannian' statistical mechanics instead works with density operators \textit{understood as individual mixed states}. But nothing at the level of the mathematics will distinguish the two approaches. . . . In the case of quantum theory, . . . there \textit{is} no difference between the two conceptions.
\end{quote}
On the one hand, Wallace appears to suggest that the Gibbsian approach has an advantage, as he thinks it does in CSM, since ``[m]athematically speaking the methods used [in modern QSM] are continuous with Gibbsian rather than Boltzmannian statistical mechanics''. On the other hand, he regards it as ``mere semantics whether those methods should be called ‘Gibbsian’ or ‘Boltzmannian’'', which suggests that the dichotomy loses its force in QSM. \cite{Robertson2022-ROBISO-2} also notes that 
\begin{quote}
there is no difference in the mathematical object that represents the state of the individual system, and a probability distribution over it. Thus, in QSM, the dichotomy between `being a property of a probability distribution' and `being a property of the individual system' never arises.    
\end{quote}
She takes this to defuse the Boltzmannian's objection to ensembles, and so to favour the Gibbs entropy.\footnote{Along these lines, \cite{pittphilsci31712} argue further that QSM deflates the Boltzmannian-Gibbsian debate and that these two approaches are best understood as complementary. The second point is not unique to QSM: \cite{Myrvold2021relation} claims that the two approaches are complementary even in CSM.}

We don't think that the debate between the Gibbsian and Boltzmannian approaches is resolved, or that the latter wins, simply because the distinction between individual states and probabilistic (or statistical) states and consequently the individualist and ensemblist (or probabilistic) distinction become blurry in QSM. After all, it remains an open question, say, whether it is the quantum Boltzmann entropy or von Neumann entropy that provides the microphysical underpinning of thermodynamic entropy (as mentioned earlier in this section). Even if both are, the additional question of how they are related still needs to be addressed. To resolve the debate, one also needs to specify which notion of entropy applies to which systems and under which conditions, and, where more than one applies, which is better suited.


We do, nevertheless, think that the individualist-vs.-ensemblist way of characterizing the debate might change in QSM with the focus potentially shifting to how to handle pure states. \cite{GoldsteinEtAl2017MATE} insist that an isolated system in a pure state, whose density matrix is far from the Gibbs state or microcanonical distribution, can be in thermal equilibrium. Moreover, its entropy can be defined and can increase. (Their example of such an isolated system is a particular thermos bottle of coffee.) Being able to talk about how a pure state (under unitary dynamics) approaches equilibrium in its own terms, without resorting to subsystems or reduced density matrices, thus provides a motivation to develop their own approach. This is what underlies their definition of MATE. A notion of equilibrium that is built on reduced density matrices of subsystems would not serve the role of thermodynamic equilibrium in the same way that MATE does. And the von Neumann entropy of a pure state is zero, so it cannot be the microphysical underpinning of thermodynamic entropy. The quantum Boltzmann entropy, by contrast, can increase.

In response, a Gibbsian might argue that introducing MATE is unnecessary and there is nothing wrong if a pure state by itself cannot be said to be at equilibrium (that is, according to their first notion of equilibrium: the density matrix is invariant) or its von Neumann entropy is zero. As mentioned earlier, a pure state is the most natural analogue of a microstate. In the classical case, a microstate by itself cannot be said to be at equilibrium either for the Boltzmannian or the Gibbsian. In the Boltzmannian approach, a microstate can be said to be at equilibrium only in virtue of belonging to the phase space region of the equilibrium macrostate. In the Gibbsian approach, a microstate can be said to be at equilibrium only with respect to some coarse-grained probability distribution. Similarly, a pure state can be said to be at equilibrium only with respect to certain macroscopic observables. In the Boltzmannian approach, such observables are said to be given by thermodynamic parameters. As for the Gibbsian approach, such observables can be given by a certain coarse-grained set of variables.

With that clarification, a Gibbsian can agree that there is a sense in which a pure state of an isolated system can be at equilibrium (that is, according to their second notion of equilibrium: the expectation values of some class of observables are approximately invariant), and its entropy can be defined and increase. It's just that they offer an alternative way to capture that, which involves coarse-graining explicitly. A Gibbsian can maintain that the \textit{exact} (or fine-grained) von Neumann entropy of a pure state is zero under unitary evolution, but introduce an effective, coarse-grained density matrix whose von Neumann entropy increases (as introduced in \S\ref{sub-systemapproach}). To do that, one can identify a set of coarse-grained variables which approach a thermal state under effective dynamics and remain close to it over the timescales of interest. (ETH helps establish that the state approached via the effective dynamics is indeed thermal.) Decomposing the system into subsystems is one but not the only way to identify a set of coarse-grained variables. In that case, the coarse-grained state is the reduced density matrix of the subsystem, and its entropy increases as it becomes entangled with the rest of the system.

The Boltzmannians don't necessarily object to describing the thermalization of a pure state in terms of coarse-graining, subsystems or their reduced density matrices. What they appear to object is that this is the only way, or the fundamental way, to make sense of such thermalization. Their objection seems to derive, at least in part, from the fact that the reduced density matrix can't be the complete, fundamental description of the relevant subsystem, or let alone the total isolated system. This becomes particularly clear if one pays attention to some leading Boltzmannians' Bohmian commitments. For Bohmians, the complete physical state of the subsystem includes the particles' configuration, whose behavior is governed by the total system's wavefunction, and not just by the reduced density matrix \citep{Durr_2005}.


Although conceptually a reduced density matrix can describe an individual system, once we get to experimental results, what a density matrix (via the Born rule) yields is a probability distribution over possible measurement outcomes for a specified observable. As for how to understand this distribution as well as the status of this density matrix, different solutions to the measurement problem give different answers. If the debate between the Boltzmannian and Gibbsian approaches eventually comes down to how to understand the status of reduced density matrices (and whether entropy and equilibrium defined in terms of them account for equilibration and thermalization in the appropriate way), one cannot shy away from the measurement problem. Insofar as Boltzmannians insist thermodynamic properties are categorical, they need some story of how such properties are connected to the probabilistic outcomes in quantum mechanics.

To sum up, the distinction between the Gibbsian and Boltzmannian approaches in CSM and the debate between them more or less carry over to QSM. Although the distinction between individual states and statistical states becomes blurry in QSM, what remains in dispute is what the microphysical underpinnings of thermodynamic entropy and equilibrium are as well as how to account for the second law of thermodynamics and the approach to equilibrium. QSM does raise new questions, such as how to understand the role and physical significance of reduced density matrices, which is distinct from how to understand probability in CSM. Answering these questions relies, at least partially, on the solution to the measurement problem. So the debate between the two approaches may be partly downstream of the debate about the measurement problem.

There have been substantial developments in physics over the last 30 years in a wide variety of tools and techniques to quantitatively characterize equilibration and thermalization. The Gibbsian approach is claimed to draw from those without significant modification. Even if we grant this, it is still a non-trivial task for Gibbsians to give a rational reconstruction of that practice in a conceptually clear and satisfying way. Meanwhile, granted that the Boltzmannian approach brings conceptual clarity, one may still ask whether the Boltzmannian concepts and results can add to or at least recover the scope and power of the calculational tools and techniques to which Gibbsians can appeal.

Once a significant portion of these non-trivial tasks have been completed, it may turn out that the remaining disagreements between the Gibbsian and Boltzmannian approaches are less deep than they appear, or perhaps both of them are needed for a complete picture of statistical mechanics, and in particular for providing an adequate microphysical underpinning of thermodynamics. Nevertheless, working through the lens of this debate can elucidate the conceptual issues of QSM in physical practice and help us understand the physical significance of that practice.

\section{Arrows of time in QSM}\label{arrow}

\S\ref{totalsystemapproach} and \S\ref{sub-systemapproach} clarified various senses in which quantum systems can equilibrate, and further conditions under which equilibration can be construed as \textit{thermalization}. It is often thought that thermalization gives rise to a particular temporal asymmetry: the thermodynamic time asymmetry. However, as \citet[2]{Price2006ThermodynamicArrow} puts it, ``everyone agrees" that a problem arises from the conjunction of this thermodynamic time asymmetry and a fact about the fundamental dynamical laws:\footnote{\citet{Myrvold2020-MYRETW} has recently suggested that we focus instead on a similar but distinct problem: the problem of how \textit{invertible} dynamics at one scale, for certain observables and states, relate to \textit{non-invertible} dynamics at another scale, the scale in which we have equilibrium states and `forgetting' of micro-details.} 
\begin{quote}
    \begin{enumerate}
        \item \textbf{Thermodynamic time asymmetry}: There are many common and familiar physical processes, collectively describable as cases in which entropy is increasing, whose corresponding time-reversed processes are unknown or at least very rare.
        \item \textbf{Time-reversal invariance}: The dynamical laws governing such processes show no such [time]-asymmetry...
    \end{enumerate}
\end{quote}
If the fundamental dynamical laws are time-reversal invariant, so that every allowed process has a dynamically allowed time-reversed counterpart, why do we observe a thermodynamic time asymmetry? This is the \textit{problem of the thermodynamic arrow of time}. 

A prominent solution, owing to \citet{Albert2000}, is the \textit{Past Hypothesis}. The Past Hypothesis states that there exists a macroscopic low-entropy boundary condition at one end of time, for the \textit{universe}'s initial macro-state. Together with suitable dynamics and the Statistical Postulate, which essentially demands that microstates are distributed microcanonically with respect to the initial macrostate of the universe, this special boundary condition is intended to explain why entropy-increasing behavior is typical towards the future. 
\citet{Loewer2020-LOETMV-2} calls the resulting proposal the `Mentaculus'. It is the `probability map of the universe' comprising: (1) the fundamental time-reversal invariant dynamical laws, (2) the Past Hypothesis, and (3) the Statistical Postulate.

As we'll see, although the main ideas from the context of CSM carry through, QSM provides some refinements and complications to these usual discussions of the thermodynamic arrow of time.

\subsection{Quantum past hypotheses}\label{subsec:quantumph}

The classical Past Hypothesis must also be adapted for QSM. We obtain three proposals for grounding the arrow of time: the Quantum Mentaculus, the Wentaculus, and a recent proposal due to \citet{WallaceForthcomingLocalVacuum}. 

Recall that, in the total-system approach, a macrostate corresponds to a subspace of Hilbert space. The quantum Past Hypothesis accordingly places the universe's initial pure state within a particular subspace $\mathcal H_{\mathrm{PH}}$, where $\mathcal H_{\mathrm{PH}}$'s dimension is small relative to the dimension of the relevant energy shell, giving the associated macrostate a low $S_{\mathrm{qB}}$. 
Then, the quantum Statistical Postulate assigns a uniform probability measure over the normalized vectors in this subspace, in addition to the quantum probabilities associated with any given state. Together with unitary dynamics, these two postulates explain, as with the classical Mentaculus, why entropy-increasing behavior is typical among these initial states \citep[\S3.1]{Chen2022HumeanUnification}. 

However, \citet{Chen2021-CHEQMI, Chen2022HumeanUnification, Chen2024-CHETWD-2} proposes a further refinement, the `Wentaculus'. Recall our earlier discussion of whether a density matrix can represent the fundamental state of an isolated system. Chen takes this possibility seriously for the universe itself, introducing an \textit{Initial Projection Hypothesis}:
\begin{equation}
\hat\rho(t_0)
=
\frac{\hat P_{\mathrm{PH}}}{\dim\mathcal H_{\mathrm{PH}}},
\label{eqn:wentaculus}
\end{equation}
where $\hat P_{\mathrm{PH}}$ is the projection onto the Past-Hypothesis, low $S_{\mathrm{qB}}$, subspace. In turn, the hypothesis selects a \textit{unique} initial quantum state which is maximally mixed within that subspace. Crucially, this density matrix represents the universe's actual quantum state. There is no further pure state about which it represents our ignorance, nor an external environment whose degrees of freedom we have traced out. A separate Statistical Postulate over possible initial quantum states is consequently unnecessary -- making the Wentaculus simpler than the Mentaculus on this count.

Instead of the maximally mixed state in the Wentaculus, \citet{WallaceForthcomingLocalVacuum} proposes a different past hypothesis for explaining the arrow of time. Arguing from cosmological considerations, Wallace suggests a unique initial state of the universe: the local Bunch-Davies vacuum quantum state that evolves over time during inflation (the universe's early period of rapid expansion), leading to a superposition of histories with spatial variations in the distribution of matter and energy. Wallace worries precisely about the open-ended, `placeholder', nature of the macro-conditions assumed in Albert's original Past Hypothesis (as well as the Mentaculus and Wentaculus). With the Bunch-Davies vacuum, Wallace's proposal avoids specifying the fundamental initial condition through an entropy-defined macrostate partition, suggesting that all we need, in order to explain the current macrocondition of the world, is just (1) the assumed effective dynamics of gravity and matter, including inflationary physics, and (2) a distinct Vacuum Past Hypothesis that ``the world came into being (or at least coalesced out of Planck-scale physics) in the local quantum vacuum state for a homogeneous, isotropic, inflationary spacetime". As he frames his proposal,\footnote{Here, nomic vagueness means vagueness in what the laws specify.}
\begin{quote}
    ...we have it in a format simpler than Albert guessed. There is no macrostate partition (at least in the lawlike part), and hence no perhaps problematic blurring of macroscopic and fundamental; there is no nomic vagueness; there is no need for a Statistical Postulate, and so no puzzle about how the probabilities of that Postulate should be understood. \citep[18]{WallaceForthcomingLocalVacuum}
\end{quote}
Wallace's proposal appears attractive. However, one open question concerns the sense in which this proposal explains our earthly macro-conditions -- hot beer, cold coffee, and so on. One thing that the classical Past Hypothesis -- and its associated package deals -- supposedly has going for it is that they jointly purport to explain (modulo blurriness, vagueness, probabilities and so on) why a \textit{thermodynamic} asymmetry emerges. How precisely does the Vacuum Past Hypothesis, together with the dynamics, explain the thermodynamic behavior of the sub-systems studied above, and what further assumptions are required to connect Wallace's proposal to these local processes? While \citet[\S10]{WallaceForthcomingLocalVacuum} explicitly argues that the Vacuum Past Hypothesis can explain the anisotropies in the cosmic microwave background and ``provide the seed for structure formation, and ultimately for the anisotropies that lead to stars and planets", it remains unclear how it explains the increasing \textit{thermodynamic} entropy of sub-systems on the scale of our early macro-conditions. Of course, Wallace would likely think that the Vacuum Past Hypothesis \textit{can} perform the relevant explanatory work. Defenders of the Mentaculus-type explanations may beg to differ. 

\subsection{Time and entanglement}\label{subsec:timenentanglement}

Let us return now to the sub-system approach introduced in \S\ref{sub-systemapproach}. As we saw, dephasing explained how expectation values of sub-system observables can remain close to stationary values for most times, while MITE-ETH introduced further conditions connecting these stationary values to approximate thermal equilibrium. These seem to introduce a further class of physical time asymmetries, with precise operational meanings. In particular, for some pure total state, we saw how sub-systems with low $S_{\mathrm{vN}}$, with low entanglement with their environments, can approach reduced states with higher $S_{\mathrm{vN}}$ under the conditions discussed above over time. This can be true without assigning the entire universe a thermodynamic macrostate and its associated $S_{\mathrm{qB}}$.\footnote{What follows assumes that sub-systems are meaningful, of course; the worry from footnote 4 returns.}

However, explaining how entanglement increases over time \textit{if} the sub-system began relatively unentangled with its environment, and how equilibration subsequently occurs in time (even via master equations), isn't quite a complete story for explaining time's arrow. In particular, \textit{why} do we so often encounter sub-systems whose initially low entanglement subsequently increases (rather than the other way around, so that things tend towards `disentangling')? Unitary dynamics alone does not impose any such initial condition. Following the familiar reasoning from \citet{Albert2000}, \citet[\S4]{AlKhaliliChen2024} accordingly propose an \textit{Entanglement Past Hypothesis}: ``At one temporal boundary, the universe has very low entanglement.'' In particular, the universe began with very little entanglement between its \textit{sub-systems} -- with appropriate dynamical conditions, this explains (1) why entanglement increases, and (2) why entanglement's increase is directed towards the future. This presents a distinctive initial condition for the universe by specifying a pure initial state with low entanglement relative to a given division into parts. 

But there seems to be an indeterminacy here in what arrows one obtains from the Entanglement Past Hypothesis. \citet{AlKhaliliChen2024}'s specific proposal aims to explain the \textit{decoherent} arrow -- specifically, an asymmetry in environmentally-induced decoherence over time. In their model, distinct possible sub-system states become entangled with distinguishable macroscopic environmental states, suppressing interference between these possible sub-system states and resulting in decoherence. However, as they note, environmentally-induced decoherence is narrower than entanglement: ``The former relies on the latter, but the reverse is not true''. For instance, as we saw in \S\ref{subsub:MITEETH}, dephasing can support sub-system equilibration under the various conditions introduced there. This, in turn, plus the Entanglement Past Hypothesis, seems to support a further set of \textit{entanglement arrows of time}, relative to the various scales at which sub-systems' $S_{\mathrm{vN}}$ increases (and fluctuates or recurs). Note, crucially, that these changes in entanglement do not by themselves lead to the persistent suppression of interference in some relevant pointer basis -- and hence to decoherence.

These approaches based on the entanglement of sub-systems and their environment differ from those based on Albert's Past Hypothesis or its quantum extension: the initial low-entanglement state does not need to have a low macroscopic entropy, in the sense of $S_{\mathrm{qB}}$. One instead postulates that the initial pure state is \textit{such that} its various parts are weakly entangled with each other so that each sub-system has low $S_{\mathrm{vN}}$. Of course, specifying this condition requires specifying those parts, and what it means for the world to be partitioned into `sub-systems', but it does not require that the \textit{entire universe} itself has a determinate macroscopic state and hence $S_{\mathrm{qB}}$.\footnote{This shares an emphasis on sub-systems found in the `open systems view' \citep{Cuffaro2024, CH2026}. However, there's one caveat: the Entangulus assumes \textit{some} pure universal state evolving unitarily, so that sub-system $S_{\mathrm{vN}}$ appropriately measures entanglement with the remainder of the universe. \citet{Cuffaro2024}'s view may allow fundamental non-unitary dynamics and possibly mixed universal states, on which sub-system $S_{\mathrm{vN}}$ no longer measures entanglement alone.}
  
Precisely what this package of ideas might look like is best left as an open question, though we suggest a sketch of an entanglement-based `Entangulus' framework that could perhaps mirror Mentaculus-style explanations.\footnote{\citet{WallaceForthcomingLocalVacuum}'s vacuum state may be compatible with the Entangulus, depending on the choice of sub-systems, observables, and spatial and temporal scales, and on whether appropriate dynamical conditions hold -- although the vacuum is certainly initially entangled across spatial regions, it may yet accommodate further entanglement growth (see e.g. \citet{Boutivas_2024}). But Wallace does not explicitly impose any low-entanglement conditions on his preferred initial state, so we leave this as an open question.} Given what we have discussed above, this would involve the following ingredients: 
\begin{enumerate}
    \item \textbf{Entanglement Past Hypothesis}: the universe began in an initial pure state with low entanglement entropy, i.e., $S_{\mathrm{vN}}$, between its sub-systems,  
    \item \textbf{Time-Reversal Invariant Laws}: unitary evolution generated by a time-reversal-invariant Hamiltonian, 
    \item \textbf{Scale-Relative Equilibration}: a family of scale-relative conditions for dynamically explaining equilibration on different temporal and spatial scales for different observables.
\end{enumerate}
What kind of conditions? This framework allows for a spectrum of possible stories for equilibration. We have seen two pieces along a spectrum: the conditions required for dephasing allow for a minimalist approach to equilibration, while MITE-ETH, together with the equilibration conditions, provides a story for thermalization of the relevant sub-systems. But, in between, if certain subsystems are approximately constrained by additional conserved quantities so that they are `near-integrable', they might also satisfy generalized ETH conditions and `prethermalize' to `Generalized Gibbs Ensembles' for long times, before \textit{further thermalizing} on even longer timescales -- more scale-relativity (see footnote \ref{fn:scales}). Crucially, each of these sets of conditions on the dynamics and initial state \textit{would} make equilibration behavior at appropriate scales typical given an initially weakly entangled sub-system, as we saw from \S \ref{sub-systemapproach}. To make things a little more concrete, for each choice of equilibration, we need to specify two features of our shell of conserved quantities for the universe -- note that this is \textit{not} necessarily thermodynamic and a pure state in this shell need not have a well-defined $S_{\mathrm{qB}}$. First, the width of the energy shell: dephasing-based equilibration does not need a narrow energy distribution, whereas the ETH-based thermalization argument above requires one. Second, the conserved quantities that are involved: including additional, possibly quasi-local, conserved quantities associated with integrability \citep{CauxMossel2011}, leading to generalized ETH-type explanations. Again, note that multiple explanations can also co-exist at different scales: systems can also be near-integrable (and prethermalize) on some timescales while thermalizing at other timescales \citep[\S8]{DAlessioEtAl2016}. This provides a broad framework for conceptualizing time's arrow given QSM, with fine-grained details subject to the particular physics of interest.\footnote{Of course, this, in turn, requires reconciling these quantum sub-systems with gravitational physics and quantum cosmology.}
\begin{figure}[ht]
    \centering
    \begin{subfigure}{0.7\textwidth}
        \centering
        \includegraphics[width=\linewidth]{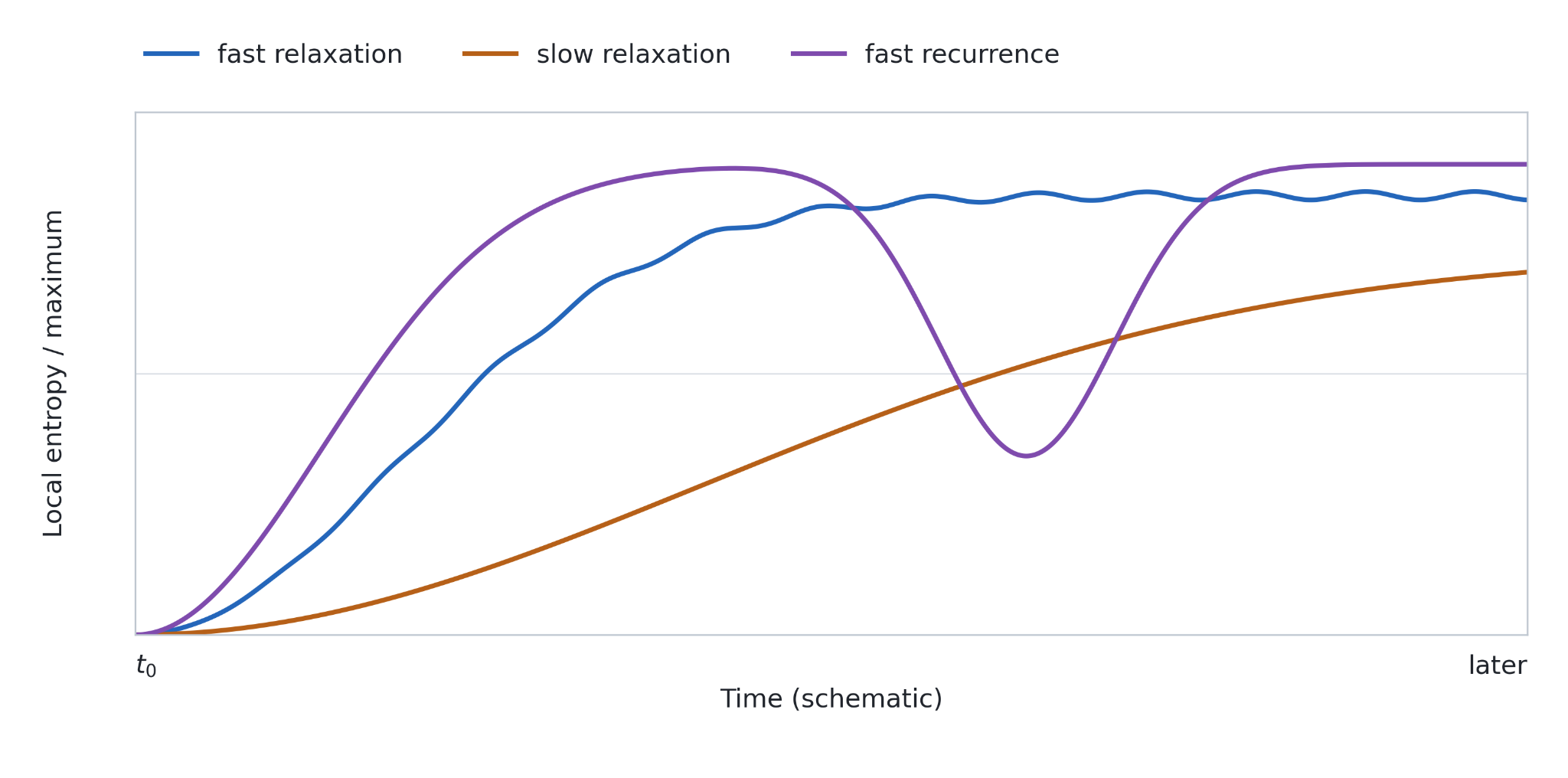}
        \caption{\scriptsize  Even if the total state is pure and $\Delta S_{\mathrm{vN}} = 0$, sub-systems can exhibit fluctuations and recurrences at various timescales. Here we have three kinds of behaviors given some timescale: fast equilibration, slow equilibration, fast recurrence.}
                \label{fig:first}
    \end{subfigure}
      \begin{subfigure}{0.7\textwidth}
        \centering
        \includegraphics[width=\linewidth]{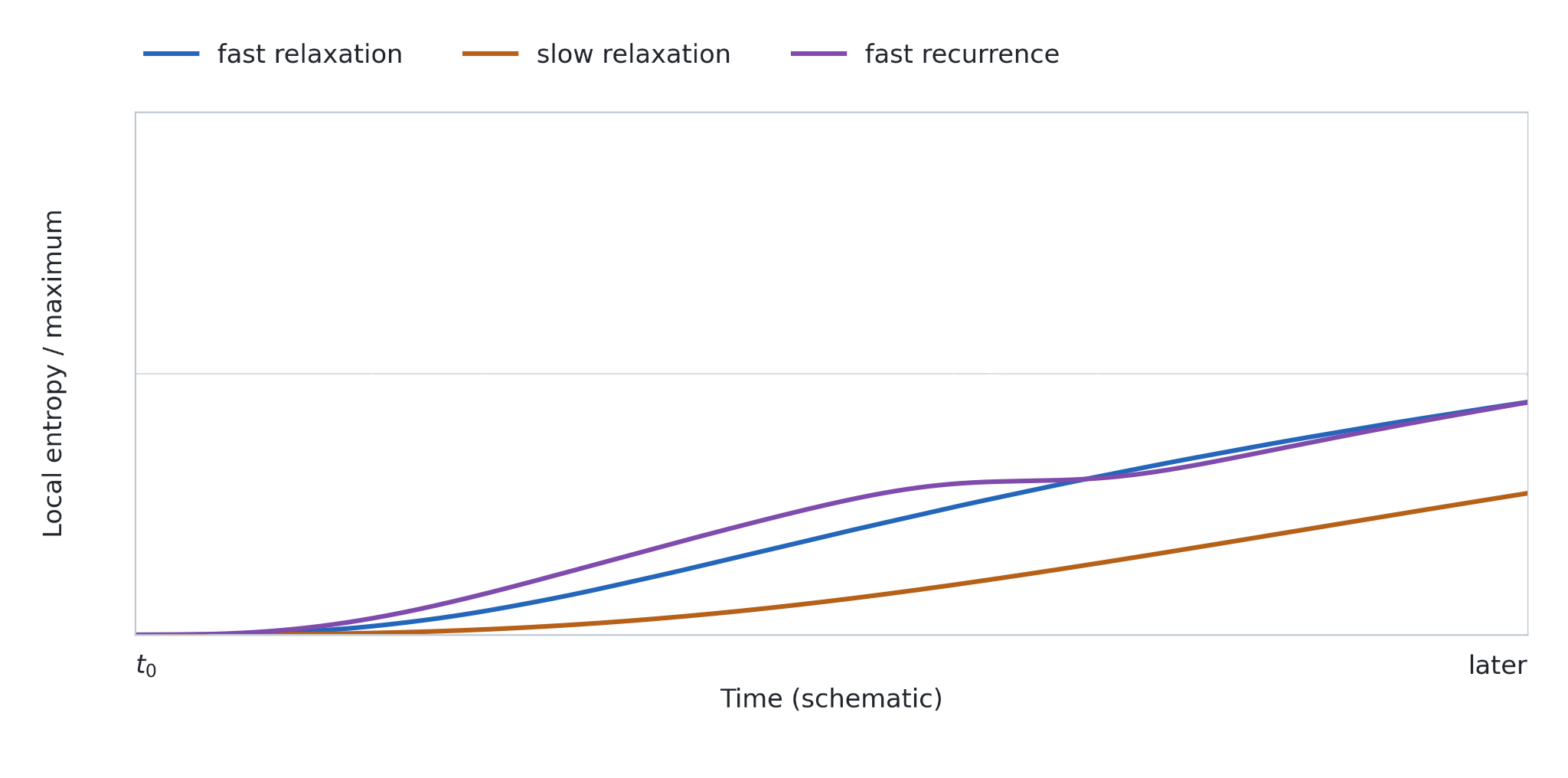}
        \caption{\scriptsize But at a coarser temporal resolution, these different arrows may yet `point in the same direction'. Which scales are more important -- if there is such a thing -- for understanding the entanglement arrow of time?}
        \label{fig:second}
    \end{subfigure}
    \caption{Fragmented arrows and a global arrow.}
    \label{fig:zero}
\end{figure}

Consider one particular choice of scales, the ones at which MITE entails MATE for macroscopic sub-systems and associated macroscopic observables \citep[\S 4.3.2]{GoldsteinEtAl2017MATE},\footnote{MITE does not generally entail MATE. See footnote 24.} and suppose that the relevant systems satisfy MITE-ETH. Given the initial low-entanglement state of the universe, the laws, and suitable equilibration conditions, the Entangulus provides a framework for explaining why such sub-systems thermalize or are already thermal, and spend most of their time close to thermal equilibrium. It also explains why macroscopic observables are sharply concentrated around the usual equilibrium values in thermal settings, up to a choice of grain. Thus the Entangulus, like other Mentaculus-type explanations, explains familiar processes such as hot coffee cooling and cold beer warming when brought into contact with an environment of lower/higher temperature, and more generally why initially nonthermal sub-systems most likely approach thermal equilibrium. Nonetheless, it is important to recognize that this is just one particular choice of scales: for macroscopic observables, macroscopic spatial scales, and a certain choice of timescales.

More generally, this macroscopic story for thermalization is compatible with the rampant scale-dependence discussed across \S\ref{sub-systemapproach}, the timescales of quantum recurrence theorems,\footnote{See \citet{Wallace2015Recurrence} for how recurrence theorems survive into QSM.} and experiments showing observable recurrences.\footnote{There are nowadays experimentally accessible recurrences for particular observables, even for `large' many-body systems (by the lights of quantum mechanics). Selected observables in these systems recur on experimentally accessible timescales without requiring uniform recurrence of the total system. For example, \citet{BernienEtAl2017} observed persistent oscillations for particular preparations of an array containing up to 51 atoms. Likewise, \citet{RauerEtAl2018Recurrences} observed recurrences of correlations in superfluids containing thousands of atoms, following an intermediate state with thermal-like properties. See also \citet{SerbynEtAl2021ScarsReview} for discussion of recurrences in `quantum many-body scars'.} These all suggest that different sub-systems may equilibrate or thermalize, and fluctuate or recur, on different timescales. Which sub-systems can be treated as thermal also depends on the observables of interest. In turn, finding \textit{`the'} arrow of time through the sub-system perspective, e.g. via something like the Entangulus, may lead to fragmentation even given a common low-entanglement past boundary: relative to different scales and choices of observables, different sub-systems can point in different directions at a time, such that some have increasing $S_{\mathrm{vN}}$ even as others have decreasing $S_{\mathrm{vN}}$, supporting a variety of arrows of time -- see Fig. \ref{fig:first}. This echoes what \citet{PhysRevE.81.061130}, in a similar proposal, call a ``quiver'' of arrows: their analysis focuses on the many arrows of time derivable from correlations and interactions of different collections of sub-systems, suggesting that ``thermality may appear at various levels of coarse graining on the collection of subsystems''.\footnote{See \citet{yates2025localarrowstimequantum} for concrete realizations of these ``local arrows of time'', and how these might help us better understand quantum error correction in a fine-grained way.}  Furthermore, the \textit{choice} of sub-systems and observables can itself be scale-relative (see e.g., \citealt{Rovelli2017-ROVITA}); as we emphasized in \S\ref{subsec:equilibrium}, the concept of equilibrium should depend on how, e.g., observation timescales compare with relaxation timescales \citep{Rovelli2025BackToReichenbach}.\footnote{These, in turn, all seem to lend support to a more `Reichenbachian' analysis of time's arrow \citep{Fernandes2022DirectionTime}, though work needs to be done in filling out the story given QSM.}

Furthermore, the Entangulus introduces one more explicit source of scale-relativity: how well we resolve such fluctuations and recurrences depends on how fine-grained we want our description of these arrows to be. If our descriptions are too coarse to track `small enough' fluctuations and recurrences, they might nonetheless pick out a single arrow after all -- see Fig. \ref{fig:second}. For instance, we could restrict attention to some timescale, spatial scale, or choice of observables, so that these differences `wash out'. But is there a `one true scale' determining all these scales -- what would motivate such a choice as a matter of ontology (rather than the fact that humans happen to live at `macroscopic' scales)? Correspondingly, is an explanation of equilibration via, say, dephasing enough for recovering an arrow of time, or do we require \textit{thermalization}? Finally, how should we understand the story told here, given some solution to the measurement problem? Many questions remain open for those seeking to develop an `Entangulus' for the problem of time's arrow.

\section{Thermodynamic concepts and their limits} \label{kinds}

In much of the discussion so far, and especially in \S2, we have implicitly assumed that classical thermodynamic concepts such as `temperature', `thermal equilibrium', or `entropy' do, in fact, find analogues in QSM. This is a common methodological aim in QSM; for instance, \citet[3]{Mehboudi_2019} assert that quantum thermodynamics is concerned with ``... the challenge of consistently redefining the usual thermodynamic variables (i.e. ‘heat’, ‘work’, or ‘temperature’), or even reformulating the laws of thermodynamics to make them applicable to systems which are not macroscopic, but fully quantum." The goal, then, is to find new ways to define the `usual', classical, thermodynamic variables in QSM beyond the macroscopic domain of classical thermodynamics. But philosophical questions arise immediately: in what sense do we, in fact, successfully find analogues of classical thermodynamic properties in QSM? What sorts of analogies suffice to justify the application of thermodynamic reasoning to systems in QSM? 

One reason we might care about such questions concerns a theoretical motivation: what are the limits of thermodynamics as a theory? In what sense does thermodynamics apply to various physical systems in various domains, in virtue of what, and to what extent? \citet[33]{einstein_autobiographical_1946} famously proclaimed that classical thermodynamics ``is the only physical theory of universal content concerning which I am convinced that, within the framework of the applicability of its basic concepts, it will never be overthrown.” But what is the `framework of applicability' here? To what extent can we assume that quantum systems are thermodynamic, and in what sense? In turn, what sort of thermodynamic explanations are applicable to quantum systems, and which are illegitimate? These questions connect with old debates about the extent to which the various formal analogies between thermodynamics and statistical mechanics justify extending thermodynamics into statistical mechanics \citep{Callender2001TakingThermodynamics, Batterman2010ReductionRenormalization}. But they also connect to recent debates elsewhere, e.g. in black hole physics: although black holes might seem incredibly exotic, it turns out that there is a sense in which they are thermodynamic objects -- but in what sense, and to what extent \citep{DoughertyCallender2016BlackHoleThermodynamics, Wallace2018-WALTCF-9}? One way to make these questions more precise is by way of `consilience' analyses, of the sort found in \citet{ChuaForthcoming-CHUTTO-6, Chua2026Pressure, Chua2023TFallsApart, ChuaForthcomingQuantumWork}: consider the different theoretical roles through which a thermodynamic concept acquires its physical meaning in familiar domains, and holistically assess how these roles (fail to) extend into new domains. In studying how these theoretical roles relate and extend across domains, we gain more clarity about what it takes for these roles to jointly agree, what survives into new domains, and what sorts of analogies/disanalogies obtain. These comparisons, in turn, can guide us in answering hard conceptual questions about the `framework of applicability' of thermodynamics -- and perhaps other theories as well. 

As we'll see below, similar questions arise in QSM: although we cannot fully recover temperature or work in various exotic domains of quantum mechanics, we can nonetheless recover `close enough' concepts that retain some of their familiar theoretical roles. Are these really thermodynamic concepts, or are they merely formal analogues? 

\subsection{Temperature}

Consider the temperature: its physical meaning in ordinary equilibrium thermodynamics is uncontroversial, in virtue of playing various theoretical roles -- in \citet{Chua2023TFallsApart, Chua2026Pressure, ChuaForthcoming-CHUTTO-6, ChuaForthcomingQuantumWork}'s framework, the concept is \textit{consilient} with respect to these theoretical roles. In particular, thermometers agree on the measured value of temperature in operational terms and it determines heat flow between initially non-interacting bodies via the Zeroth and Second Laws of Thermodynamics. Equilibrium statistical mechanics, in turn, connects these roles to the parameter $T$ determining the Gibbs state that represents thermal equilibrium for a given Hamiltonian, jointly defining a consilient temperature concept. The question, however, is whether and how these connections survive when we consider distinctively quantum systems, interactions, and states. There are many ways in which temperature breaks down in such contexts, but let us consider just one case of recent interest: temperature's role in tracking heating and cooling. 

In ordinary equilibrium thermodynamics, the temperature characterizes \textit{both} a body's capacity to heat colder bodies \textit{and} its capacity to cool hotter bodies. This, in turn, lets us determine a single parameter $T$ that orders systems from colder to hotter ones. CSM, in turn, connects $T$ to statistical descriptions via, again, the system's Gibbs state. However, this package falls apart when we generalize temperature to arbitrary non-equilibrium quantum states. 

To understand this breakdown, we need to explicate what it means for a body to have a capacity to heat cooler bodies, and cool hotter bodies. \citet{LipkaBartosikEtAl2023Temperature} provide one such explication: we begin with a system $A$ in some (possibly non-thermal!) state $\hat\rho_A$, and a reference system $B$ in a Gibbs state at temperature $T$. Crucially, the systems are initially uncorrelated, so their joint state is $\hat\rho_A\otimes\hat\rho_B(T)$. Now, we allow an interaction described by a unitary operator $U$ satisfying $[U,\hat H_A+\hat H_B]=0$, where $\hat H_A$ and $\hat H_B$ are the two systems' Hamiltonians. Their combined expected energy is conserved, so any increase in $B$'s expected energy corresponds to a decrease in $A$'s expected energy, and vice versa. With $B$ a reference system with a well-defined temperature, heating is simply an ability to increase $B$'s expected energy, while cooling is an ability to decrease it.

Given this set-up, there are two questions we can ask. First, how cold can $B$ initially be while $A$ can still absorb expected energy and cool it further? Second, how hot can $B$ initially be while $A$ can still transfer energy to it, heating it further? Without assuming that these heating and cooling capacities are tied to the same temperature concept, we can introduce the `cold' temperature $T_c$ and the `hot' temperature $T_h$. When $A$ is in a Gibbs state, these two temperatures agree. As it turns out, for suitable states outside equilibrium, $T_c<T_h$. If $B$ has a temperature between $T_c$ and $T_h$, \citet{LipkaBartosikEtAl2023Temperature} show how the same system $A$ can heat \textit{and} cool $B$ (via different interactions). Out of equilibrium, a system with a definite mean energy can nonetheless have distinct heating and cooling temperatures.

To understand how this happens, recall from \S\ref{QSMformalism} that the diagonal values of $\hat\rho_A$ in the energy basis give us the probability distribution over possible energy outcomes. Consider any two such outcomes, $e_i<e_j$, with probabilities $p_i$ and $p_j$. If, for instance, $p_i=0.6$ and $p_j=0.3$, obtaining the lower energy is twice as likely as obtaining the higher energy. The Gibbs formula connects precisely this relative likelihood to temperature. For a Gibbs state at temperature $T$, we have from \eqref{Gibbsstate}
\begin{equation} \label{relprob}
\frac{p_i}{p_j}
=
e^{(e_j-e_i)/(k_BT)}.
\end{equation}
For a given energy difference, increasing $T$ makes the higher energy less unlikely relative to the lower energy. Thus, if we know the energy difference and how the two probabilities compare, we can ask what temperature would counterfactually reproduce such a relative likelihood if the state \textit{were} a Gibbs state. Note that this can be answered even when the system's actual state is not thermal: thermal states can play a conceptual role \textit{even when they don't apply simpliciter}. Taking any $e_i, e_j$, we can imagine a two-level system with the same energy difference $e_j - e_i$ and ask what temperature its hypothetical Gibbs state would need to reproduce the appropriate $p_i/p_j$ from \eqref{relprob}. Solving $\eqref{relprob}$ for temperature gives:
\[
T_{ij}
=
\frac{e_j-e_i}{k_B\ln(p_i/p_j)}.
\]
This is the `virtual temperature' associated with these two levels \citep{BrunnerEtAl2012VirtualTemperatures}. One can check that applying this procedure to any pair recovers the same temperature for a Gibbs state. However, an arbitrary non-equilibrium state need not do so.

Consider a simple example of a system $A$ with three equally spaced energy levels:\footnote{Here, I set $\frac{\epsilon}{k_B}=1\,\mathrm K$.}
\[
(e_0,e_1,e_2)=(0,\epsilon,2\epsilon).
\]
Suppose that the first increase in energy halves the associated probability, while the second divides it by three. Thus, these probabilities cannot all belong to a Gibbs state at one temperature. But we can nonetheless find something `thermal-like'. In particular, notice how the two overlapping pairs each give a Gibbs distribution when suitably normalized:
\begin{equation}
\underbrace{
  \frac{1}{0.9}
  \begin{pmatrix}
    0.6 & 0\\
    0 & \boxed{0.3}
  \end{pmatrix}
}_{T_{01}\approx 1.44\,\mathrm K}
\;\xleftarrow{\;(e_0,e_1)\;}\;
\hat\rho_A=
\begin{pmatrix}
  0.6 & 0 & 0\\
  0 & \boxed{0.3} & 0\\
  0 & 0 & 0.1
\end{pmatrix}
\;\xrightarrow{\;(e_1,e_2)\;}\;
\underbrace{
  \frac{1}{0.4}
  \begin{pmatrix}
    \boxed{0.3} & 0\\
    0 & 0.1
  \end{pmatrix}
}_{T_{12}\approx 0.91\,\mathrm K}.
\label{eq:overlapping-virtual-temperatures}
\end{equation}
Now consider a two-level reference system $B$, initially uncorrelated with $A$, with an energy gap $\epsilon$ and
temperature $T_B$ such that 
\[
T_c=T_{12}
<
T_B
<
T_{01}=T_h.
\]
Because $B$ is colder than $T_{01}$, an energy-conserving interaction with $A$'s \textit{lower} pair of energies can heat $B$. But because $B$ is hotter than $T_{12}$, an energy-conserving interaction via the \textit{upper} pair can cool it instead. \textit{The same initial state of $A$ can heat or cool $B$}, depending on the interaction \citep{LipkaBartosikEtAl2023Temperature}.

The upshot is that, in certain cases, \textit{even non-equilibrium systems behave thermodynamically} in a sense, when we focus on particular energy transitions. A single non-thermal system can have many `temperatures', and a single thermal system, in turn, can be heated \textit{or} cooled by a system in one fixed initial state, depending on the interaction through which energy is exchanged. More generally, for positive virtual temperatures, \citet{LipkaBartosikEtAl2023Temperature} argue that the smallest and largest virtual temperatures determine the limiting cooling and heating capacities of $A$. The colder virtual temperature sets the lower limit on reference temperatures that the system can cool, while the hotter virtual temperature sets the upper limit on reference temperatures that it can heat. 

On the one hand, this is a breakdown of the consilience of classical temperature: in seeking a quantity that can play its classical role of determining heat flow in the quantum domain, we no longer find a unique quantity that can play this role completely (this also complicates the philosophical folklore that `temperature is mean kinetic energy'). Classically, calling $A$ hotter than $B$ tells us that $A$ can heat $B$ (and thus not cool it): this defined an ordering in terms of a \textit{single} temperature. However, as we just saw, the same initial state of $A$ supports \textit{both} heating and cooling. On the other hand, nonetheless, we can find `temperature'-like terms, each playing distinct theoretical roles and only in new interaction-dependent ways -- even if they are no longer strictly `thermodynamical'. In what sense are they `thermodynamic', and how do we assess such extensions?

\subsection{Work}

Consider another core concept of classical thermodynamics -- the work.\footnote{See \citet{MYRVOLD2011237} for philosophical discussion concerning the work/heat distinction.} The classical work concept plays a variety of conceptual roles: it enables operational comparisons of the mechanical effects of different processes, such as lifting a weight, for one. And it plays a mechanical role in terms of forces acting over distances, which is connected to an energetic role, in terms of changes in kinetic energy, via the work-energy theorems. Its thermodynamic role connects mechanical work to the concept of heat via the First Law of Thermodynamics. Statistical mechanics, in turn, connects work along individual processes to statistical averages and fluctuations. 

However, in recent decades, there has been much controversy surrounding the appropriate definition of work in quantum thermodynamics.\footnote{See \citet{BaumerEtAl2018, TalknerHanggi2016aspect, CampisiEtAl2011} for reviews of this debate over recent decades.} This problem is made perspicuous by a recent `no-go theorem' due to \citet{PerarnauLlobetEtAl2017}. In particular, they ask whether there can be a `universal' measurement scheme for work which preserves its energetic and operational roles. Here, `universal' means that the measurement scheme applies to \textit{any} initial quantum state without requiring the apparatus to be adjusted to that state: in particular, it should apply to quantum states with or without coherences in the energy basis, even if the probabilities can, of course, vary with the state.\footnote{Formally, the scheme is represented by a positive-operator-valued measure, with $p(W)=\operatorname{Tr}(\hat\rho M_W)$, $M_W\geq0$, and $\sum_W M_W=\hat I$. The operators may depend on the process, but not on the initial state $\hat\rho$.} The question is whether the resulting work statistics can jointly preserve two roles played by the classical work concept.

First, consider the energetic role. A system isolated from heat exchange undergoes an externally driven process, represented by a unitary operator $U$, with its Hamiltonian changing from $\hat H$ to $\hat H'$. Using the formalism introduced in \S\ref{QSMformalism}, its expected energy change along this process is
\[
\langle W\rangle_{\mathrm{unitary}}
=
\operatorname{Tr}(\hat H'U\hat\rho U^\dagger)
-
\operatorname{Tr}(\hat H\hat\rho).
\]
We identify this with the expected work done on the system. The first requirement is that averaging the measured work values reproduces this quantity for every initial state. Call this the \textit{unitary condition}. It preserves the connection between work and energy changes under the system's dynamics.

Second, consider the operational role. We can measure the system's initial energy, allow it to evolve under $U$, and then measure its final energy. The difference between these recorded outcomes, $W_{if}=e_f'-e_i$, is the work assigned to one particular run of the experiment, while repeating this two-point measurement scheme (TPM) gives us a distribution of recorded $W_{if}$. The second requirement is that a proposed universal scheme reproduces this \textit{full distribution} whenever the initial state has no coherence between different energies. Call this the \textit{TPM condition}. It preserves the work statistics associated with the classical limit \citep{PerarnauLlobetEtAl2017,BaumerEtAl2018}.

So far so good. But the difficulty of reconciling these two roles becomes manifest when we consider an initial state with coherence in the energy basis: these off-diagonal terms can contribute to the final expected energy under unitary evolution. Yet, in the TPM measurement scheme, the initial projective energy measurement essentially \textit{removes these terms} from the system's state. As such, although this measurement still preserves the initial expected energy, it changes the state on which $U$ acts, and hence can change the final expected energy. When this happens, the expected difference between the two measured energies differs from the expected energy change of the unmeasured process: the two conditions will not agree about the work done. \citet{PerarnauLlobetEtAl2017} prove precisely a no-go theorem to the effect that these two conditions cannot jointly hold true, \footnote{See also \citet{ChuaForthcomingQuantumWork} for discussion.} in the sense that no measurement scheme of the specified kind satisfies both conditions for all states and processes. 

\citet{ChuaForthcomingQuantumWork} connects this difficulty to the measurement problem. TPM essentially involves a double measurement problem, requiring an interpretation of projective energy measurements at both endpoints of a process. Understanding what those measurements mean, physically, requires an account of the interactions between the system and apparatus, which also change the system's subsequent behavior. This leads Chua to suggest a solution for all practical purposes (FAPP) to this breakdown of consilience: once we take into account the role of decoherence in the initial energy basis upon measurement, this provides a route to approximate agreement between the work concepts defined by the TPM and unitary conditions. 

That said, we do not get \textit{exact} agreement and consilience. Chua considers an alternative route to recovering work in QSM: by extending the classical connection between work and force into quantum domains, using the quantum potential, an additional potential entering the equations for particle trajectories found in e.g. Bohmian theories and many-interacting-worlds theory \citep{Sebens2015Quantum, HallEtAl2014Worlds}. The quantum potential defines a `quantum force' which provides new analogues of the classical work concepts, but it simply shifts the breakdown of consilience elsewhere. In Bohmian approaches, these new concepts do not fully preserve the classical concept of `force' because they violate Newton's Third Law: the wavefunction contributes the quantum potential and quantum force, yet does not react from the particles' resulting motion -- a cautionary tale for taking this `force' too seriously as a classical, Newtonian force.\footnote{See e.g. worries about the quantum potential in \citet[\S5]{sep-qm-bohm}.} But what, then, is this quantum force? That leads us to old questions to do with what the wavefunction is on
Bohmian views, which we set aside here.\footnote{
For causal interpretations, see, e.g.,
\citet{Holland1993} and
\citet[sec.~6]{Valentini2020BornRule}.
For interpretations of the universal wavefunction as a `law', see
\citet{DurrGoldsteinZanghi1997MeaningWaveFunction} and
\citet{GoldsteinZanghi2013RealityRole}.} 

In any case, it's clear that we recover something close enough to the classical mechanical role of work, but \textit{not} exactly it. Furthermore, these Bohmian work concepts do not generally satisfy the familiar relations connecting work statistics to free-energy differences, so that the relationship between the mechanical role and other familiar roles of the classical work concept breaks down anyway. Whether there are better concepts of work to be found in quantum mechanics remains to be seen -- and depends on what it means to successfully recovering work in this domain. 

\subsection{Other variables and open questions}

We have only surveyed the tip of the iceberg when it comes to what it means to extend thermodynamic concepts into QSM and quantum thermodynamics. For instance, an old debate over whether von Neumann entropy corresponds to thermodynamic entropy turns on how the physical processes in von Neumann's thought experiment should be understood, with the debate centering on the various limits, approximations, and how different entropy concepts interact with one another \citep{Shenker1999-SHEIK, HemmoShenker2006Entropy, Henderson2003, Prunkl2020, Chua2021Entropy}. A nearby conceptual question concerns whether von Neumann and quantum Boltzmann entropy should really be seen as \textit{competing} accounts of the same physical property, or if they concern different physical properties whose thermodynamic roles only happen to agree under appropriate conditions. Answering this requires careful specification of what \textit{has} the entropy, and whether we are considering the total-system approach or a sub-system one (and how they relate). In turn, we can ask how MATE and MITE relate to classical thermal equilibrium as well. Meanwhile, new questions are popping up concerning the extension of thermodynamics into so-called `strong-coupling' regimes \citep{CresserAnders2021} or `many-body localized' systems \citep{AbaninEtAl2019MBL} in QSM. There are likely many such questions that are ripe for inquiry, especially as work in QSM and quantum thermodynamics continues apace, and physicists extend thermodynamic concepts `downward' into the quantum domain in new and creative ways.

\section{Conclusion}

To briefly conclude, we have provided a brief tour of QSM and how it refines various philosophical topics concerning CSM. In QSM we find new stories for equilibration, a refinement of the classical Gibbsian-vs.-Boltzmannian debate, new arrows of time, and new questions for what it means to apply thermodynamics to our world. These all leave open questions, ripe for the picking for those interested in studying this theory, whose concepts, as Percy Bridgman would say, “smell more of their human origin" than those of many other physical theories of our world.

\bibliography{references}
\bibliographystyle{plainnat}
\end{document}